\documentclass[aps,twocolumn,nofootinbib,groupedaddress,superscriptaddress,longbibliography]{revtex4-1}

\usepackage{amsmath,amssymb}
\usepackage[normalem]{ulem}
\usepackage{graphicx}
\usepackage{multirow,makecell}
\usepackage{bm}
\usepackage{mathtools}
\usepackage{dsfont}
\usepackage{amsfonts}
\usepackage{url}
\usepackage{rotating}
\usepackage{wasysym}
\usepackage{diagbox}
\usepackage[dvipsnames]{xcolor}

\makeatletter
\newcommand\prl@runin[1]{#1\textcolor{WildStrawberry}{---}}
\newcommand\prl@heading{\@startsection{paragraph}{4}%
	{\parindent}
	{\z@}
	{-3.33pt \@plus -1.67pt \@minus -1.11pt}
	{\normalfont\normalsize\itshape\color{WildStrawberry}\prl@runin}*}
\newcommand\prlsection[1]{%
	\protected@edef\@currentlabelname{#1}
	\prl@heading{#1}}
\makeatother

\usepackage[colorlinks=true,linkcolor=RoyalBlue,citecolor=RoyalBlue,urlcolor=RoyalBlue,hypertexnames=false]{hyperref}

\newcommand{\nocontentsline}[3]{}
\newcommand{\tocless}[2]{\bgroup\let\addcontentsline=\nocontentsline#1{#2}\egroup}

\def\ba#1\ea{\begin{align}#1\end{align}}
\def\bg#1\eg{\begin{gather}#1\end{gather}}
\def\bpm{\begin{pmatrix}}
\def\epm{\end{pmatrix}}

\newcommand{\mrm}[1]{\mathrm {#1}}

\newcommand{\hf}{\frac{1}{2}}

\newcommand{\bb}[1]{{\mathbf #1}}
\newcommand{\mbb}[1]{\mathbb{#1}}
\newcommand{\bs}[1]{\boldsymbol{#1}}
\newcommand{\bk}{\bb k}

\newcommand{\bq}{\bb q}
\newcommand{\bba}{\bb a}
\newcommand{\br}{\bb r}
\newcommand{\bS}{\bb{S}}

\newcommand{\mc}[1]{\mathcal{#1}}

\newcommand{\der}{\partial}
\newcommand{\dg}{\dagger}

\newcommand{\ua}{\uparrow}
\newcommand{\da}{\downarrow}

\newcommand{\om}{\omega}
\newcommand{\sg}{\sigma}
\newcommand{\ld}{\lambda}

\newcommand{\ep}{\epsilon}

\newcommand{\ket}[1]{|#1\rangle}

\newcommand{\expv}[1]{\langle#1\rangle}

\newcommand{\id}{\mathds{1}}

\newcommand{\eq}[1]{Eq.~\eqref{#1}}

\newcommand{\fig}[1]{Fig.~\ref{#1}}

\newcommand{\nsk}{N_{\rm sk}}       
\newcommand{\nnk}{N_{n\kst}}        
\newcommand{\nE}{N_{E}}
\newcommand{\bShat}{\hat{\bS}}

\newcommand{\bE}{\bb E}
\newcommand{\kst}{\bk^*}

\newcommand{\bnhat}{\hat{\bb n}}

\newcommand{\zero}{\bb 0}

\newcommand{\mi}{M^{(1)}}
\newcommand{\mink}{\mi_{n\kst}}
\newcommand{\sdet}{\mrm{sgn}\det}
\newcommand{\cD}{\mc{D}}

\newcommand{\kp}{k \cdot p}

\newcommand{\Ed}{E_{\cD}}
\newcommand{\bt}{\bb{t}_{\cD \kst}}
\newcommand{\btau}{\bs{\tau}}
\newcommand{\vD}{v_{\cD\kst}}
\newcommand{\sD}{s_{\cD \kst}}
\newcommand{\cH}{\mc{H}}
\newcommand{\Cd}{C_{\cD \kst}}
\newcommand{\jz}{j_z}
\newcommand{\bkappa}{\bs{\kappa}}
\newcommand{\jq}{j_{\bq}}
\newcommand{\Dpm}{\cD_{\pm}}
\newcommand{\sgn}{\mrm{sgn}}
\newcommand{\stot}{s_{tot}}
\newcommand{\bstot}{\bb{s}_{tot}}
\newcommand{\bshat}{\hat{\bb{s}}_{tot}}
\newcommand{\fo}{f^{(0)}}
\newcommand{\bp}{\bb p}
\newcommand{\bphat}{\hat{\bp}}
\newcommand{\cP}{\mc{P}}
\newcommand{\iP}{I_\cP}

\newcommand{\eP}{\eta_{\cP}}
\newcommand{\aP}{A_{\cP}}
\newcommand{\vP}{V_{\cP}}
\newcommand{\chiP}{\chi_{\cP}}
\newcommand{\kP}{K_{\cP}}
\newcommand{\diag}{\mrm{diag}}
\newcommand{\cC}{\mc{C}}
\newcommand{\Og}{O_g}
\newcommand{\cM}{\mc{M}}

\makeatletter
\def\@bibdataout@aps{%
 \immediate\write\@bibdataout{@CONTROL{apsrev41Control,author="08",editor="1",pages="0",title="0",year="0"}}%
 \if@filesw\immediate\write\@auxout{\string\citation{apsrev41Control}}\fi
}
\makeatother

\newcommand{\ourtitle}{Topological Edelstein effect of momentum space skyrmions}

\allowdisplaybreaks

\begin{document}
\title{\textbf{\ourtitle}}

\author{Junha \surname{Kang}}
\affiliation{Department of Physics and Astronomy, Seoul National University, Seoul 08826, Korea}

\author{Seung Hun \surname{Lee}}
\email[Corresponding author: ]{sh2lee@utexas.edu}
\affiliation{Department of Physics and Center for Complex Quantum Systems, The University of Texas at Austin, Austin, Texas 78712, USA}

\author{Taekoo \surname{Oh}}
\email[Corresponding author: ]{taekoo.oh@ssu.ac.kr}
\affiliation{Department of Physics, Soongsil University, Seoul 06978, Korea}
\affiliation{Origin of Matter and Evolution of Galaxies (OMEG) institute, Soongsil University, Seoul 06978, Korea}

\thanks{Seung Hun Lee and Taekoo Oh contributed equally to this work.}

\begin{abstract}
The topology of Bloch wave functions often manifests as robust boundary signatures.
However, the spin texture of a band can have a nontrivial skyrmion topology even when the underlying Bloch wave function is topologically trivial, so that no boundary signature is guaranteed.
Whether these momentum space skyrmions fix a robust response is not fully understood.
Here, we show that they determine the topology of the Edelstein effect.
We track the direction of the induced spin density as we rotate a weak electric field of fixed magnitude.
For a sufficiently small Fermi pocket around a momentum space skyrmion, at zero temperature and with a relaxation time that is constant on the pocket, the spin density induced by an electric field has the same skyrmion number as the spin texture, up to a sign set by whether the pocket is electron-like or hole-like.
Our work demonstrates that spin textures carry topological information of their own, with a response beyond the bulk-boundary correspondence.
\end{abstract}

\maketitle

\let\oldaddcontentsline\addcontentsline
\renewcommand{\addcontentsline}[3]{}

\begin{figure}[t]
	\centering
	\includegraphics[width=\columnwidth]{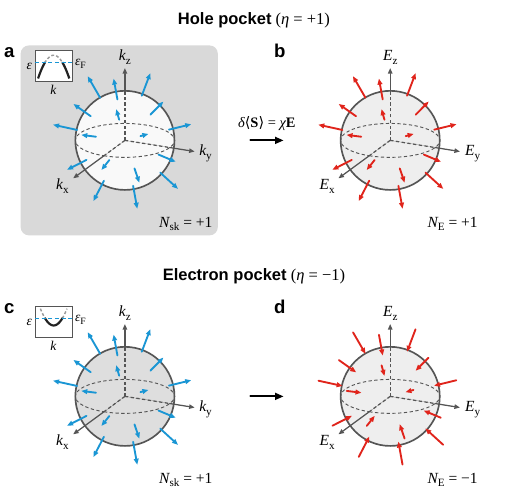}
	\caption{\textbf{Illustration of the skyrmion-Edelstein correspondence.}
		\textbf{a} Spin texture (blue arrows) on a small hole pocket ($\eta = 1$) around an MSS, whose skyrmion number on the pocket is $\nsk = 1$.
		The gray background marks the occupied states, and the inset shows the band dispersion and the Fermi level $\varepsilon_F$.
		\textbf{b} Spin density induced by an electric field $\bE$ (red arrows), drawn over the sphere of field directions.
		As the field direction covers the sphere, the direction of the induced spin density covers it once with the same orientation, which defines the Edelstein skyrmion number $\nE = 1$.
		\textbf{c} The same spin texture on an electron pocket ($\eta = -1$), where the occupied states lie inside the pocket.
		\textbf{d} The induced spin density now covers the sphere once with the opposite orientation, so that $\nE = -1$.
		For both electron and hole pockets, $\nE = \eta \nsk$.
		}
	\label{fig1}
\end{figure}

\prlsection{Introduction}
\label{sec:intro}
Topological invariants capture properties of a system that are insensitive to small perturbations, and this robustness frequently translates into stable experimental signatures.
The best-understood case is band topology, in which the topological object is the single-particle Bloch wave function.
Beginning with the prediction of chiral edge states in two-dimensional (2D) Chern insulators~\cite{Haldane1988}, this program has grown into a systematic classification of symmetry-protected topological phases~\cite{KaneMele2005Z2,FuKane2007,Bradlyn2017,Po2017,Watanabe2018,Elcoro2021}, and a broad range of anomalous signatures, from the entanglement spectrum~\cite{LiHaldane2008,Fidkowski2010} to fractionalized 0D in-gap states~\cite{Benalcazar2017,Song2020}, is now attributed to band topology.
Common to these is the bulk-boundary correspondence: a nontrivial invariant of the bulk Bloch wave functions guarantees an anomaly at the boundary for stable topological insulators~\cite{Hatsugai1993}.
However, Bloch wave functions are not the only objects that can have topological properties.
Consider the spin texture of a single band in 3D momentum space.
The number of times its direction wraps the unit sphere over a closed 2D surface is also a topological invariant, the skyrmion number.
In the literature, a texture with a nonzero skyrmion number, a momentum space skyrmion (MSS), is frequently identified with a Weyl point, and its skyrmion number is thought to be completely fixed by the Chern number on the surface, thus carrying no information beyond what band topology already delivers.
Nevertheless, this is not the case: an MSS can be realized on a nondegenerate band, which has no Weyl charge.
Furthermore, even at Weyl points, the skyrmion number is not fixed by the Chern number~\cite{Lin2022}: one can keep the Chern number intact while reversing the skyrmion number, as we concretely demonstrate using a $4$-band continuum model.
Given this freedom, what physical consequences follow from this additional topological information?
A promising candidate is the spin Edelstein effect~\cite{IvchenkoPikus1978,Levitov1985,AronovLyandaGeller1989,Edelstein1990}, in which an electric field $\bE$ shifts the spin density of the system~\cite{Vorobev1979,Shalygin2012,Furukawa2017,Furukawa2021}.
This is because the Edelstein effect is largely determined by the spin texture on the Fermi surface (FS)~\cite{Johansson2016,Yoda2015,Roy2022,GosalbezMartinez2023,He2021,Burkov2023}.
Unlike the Hall conductivity of Chern insulators~\cite{Thouless1982,Haldane1988}, however, the Edelstein susceptibility is not expected to be quantized.
The reason is that an MSS characterizes the topology of the \textit{normalized} spin texture, while the Edelstein response comes from the unnormalized spin texture.
Instead of the magnitude of the response, we turn to its topology: on a surface of constant $|\bE|$, the induced spin density defines a skyrmion number of its own.
In the linear response regime, this topology is determined by the sign of the spin Edelstein susceptibility tensor's determinant, making it a measurable quantity.
In this work, we present the \textit{skyrmion-Edelstein correspondence} (SEC), which is the topological Edelstein effect induced by MSSs.
We work at zero temperature and assume a relaxation time that is constant on each Fermi pocket.
As illustrated in \fig{fig1}, for a small Fermi pocket enclosing an MSS of either of two representative classes, the Edelstein topology is identical to the momentum space skyrmion number, up to a sign determined by whether the pocket is electron-like or hole-like.
We also present a multi-pocket version of the SEC, and introduce three sufficient conditions for preserving the single-pocket correspondence.
Crucially, we present a model where the multi-pocket SEC holds even when Weyl points of opposite chirality are enclosed by the FS.
We also present an exhaustive table of magnetic space groups describing the high-symmetry points and representations that are compatible with the SEC.
Beyond showing that band topology does not exhaust the topological data of the system, our work indicates that skyrmion topology can be measured through the Edelstein effect, opening a new direction beyond the celebrated bulk-boundary correspondence.

\prlsection{Momentum space skyrmions}
\label{sec:mss}
The skyrmion number is a topological invariant that characterizes the generalized winding of a normalized smooth vector field on a closed, oriented 2D manifold~\cite{BelavinPolyakov1975,Mermin1979,NagaosaTokura2013}.
For this reason, it is widely used as the topological invariant of a spin texture.
We define the skyrmion number of the $n$-th band on a closed surface $\Sigma$ in momentum space~\cite{Hirayama2015,Lin2022} as
\ba
N_n(\Sigma)=\frac{1}{4\pi}\int_\Sigma d\xi_1\,d\xi_2~\bShat_{n}\cdot\left(\der_{\xi_1}\bShat_{n}\times\der_{\xi_2}\bShat_{n}\right) \in \mathbb Z,
\label{eq:Nsk}
\ea
where $\bS_n(\bk)$ is the spin expectation value in the Bloch state of band $n$, $\bShat_n(\bk)=\bb S_n(\bk)/|\bb S_n(\bk)|$, and $\xi_1, \xi_2$ parameterize $\Sigma$ with an outward normal.
We define the skyrmion charge of the band at $\bk$ as $N_{n\bk}$, which is the skyrmion number evaluated on a small sphere enclosing $\bk$.
When $N_{n\bk} \neq 0$, we call this a momentum space skyrmion (MSS), and denote its momentum as $\kst$.
As long as band degeneracies and spin zeros form isolated points, $N_n(\Sigma)$ is equal to the sum of the skyrmion charges of all the MSSs on band $n$ within $\Sigma$, and is invariant upon smoothly deforming the surface unless it crosses an MSS.
Since an MSS requires the integral in \eq{eq:Nsk} to have a finite value on an infinitesimal surface, it requires a singularity of $\bShat_n(\bk)$.
This can be realized in two circumstances: first, at a zero-spin momentum (ZSM) of a nondegenerate band; we call this a nondegenerate momentum space skyrmion (NMSS).
Second, when the wave function singularity at a band degeneracy causes the spin texture itself to abruptly change.
We call this a degenerate momentum space skyrmion (DMSS).
In the following, we introduce one special class of each; from here on, NMSS and DMSS refer to these two classes.
The first class is an NMSS at a simple zero of the spin texture: we expand the spin texture around the NMSS as
\ba
\bS_{n \kst}(\bq) = \mink \bq + O(q^2)
~ \text{where}~
\bq = \bk - \kst.
\ea
When $\det \mink \neq 0$, we call this a simple zero.
Then, the skyrmion charge is given by
\ba
\nnk = \sdet \mink = \pm 1.
\label{eq:NMSS}
\ea
To leading order, $\mink$ maps a small sphere in momentum space to an ellipsoid in spin space.
The sign of its determinant tells us whether this map preserves or reverses orientation.
Note that this is the generic (i.e., without fine-tuning) case of ZSMs when there are no symmetries that set $\nnk = 0$.
The second class is a DMSS at a Weyl-like crossing, which we precisely define below.
Consider a two-fold degeneracy at energy $\Ed$, where $\cD$ denotes the degenerate subspace at the fixed momentum $\kst$.
The $\kp$ Hamiltonian is obtained by projecting onto $\cD$; up to linear order, it reads
\ba
\cH_{\cD \kst}(\bq) = (\Ed + \bt \cdot \bq) \id + (\vD \bq) \cdot \btau + O(q^2).
\ea
We treat $\bq$ and $\bt$ as column vectors; $\bt$ is a tilt and $\btau$ are Pauli matrices.
Similarly, we denote the projected spin operators as
\ba
\mc{S}^\mu_{\cD \kst} = S^\mu_{\cD}(\kst) \id + \bb{s}_{\cD \kst}^{\mu} \cdot \btau,
\ea
where $\bS_{\cD}(\kst)$, a column vector, is the total spin of the doublet at $\kst$ divided by $2$.
$\sD = (\bb{s}_{\cD \kst}^x,\bb{s}_{\cD \kst}^y,\bb{s}_{\cD \kst}^z)$ is known as the spin-$g$ tensor~\cite{AbragamBleaney1970}, which specifies how the doublet responds to a Zeeman field.
For a pure spin doublet, it is given by $\frac{\hbar}{2} \id$.
A crossing is Weyl-like when the following four conditions are met: two on the dispersion and two on the spin.
First, $\det \vD \neq 0$.
This means that the doublet forms a linear Weyl point~\cite{Murakami2007,Wan2011,Armitage2018}.
Its Weyl charge is the Chern number of the lower band evaluated on a small enclosing sphere, and is given by $\Cd = \sdet \vD = \pm 1$.
Second, $|(\vD^{-1})^T \bt| < 1$, which ensures that a small closed FS forms near the DMSS~\cite{Soluyanov2015}.
Under these conditions, the spin texture on the upper (lower) band of the doublet, denoted by $+~(-)$, is expressed as
\ba
\bS_{\pm} (\bq) = \bS_{\cD}(\kst) \pm \sD^T \frac{\vD \bq}{|\vD \bq|} + O(q).
\ea
The third and fourth conditions are $\det \sD \neq 0$ and $|(\sD^{-1})^T \bS_{\cD}(\kst)| < 1$.
On a small sphere around $\kst$, the spin traces an ellipsoid centered at $\bS_{\cD}(\kst)$; the two conditions ensure that this ellipsoid encloses the origin, so that the texture winds once.
The skyrmion charge is then
\ba
N_{\pm \kst} = \pm \sdet \sD \vD = \pm \sdet \sD \Cd,
\label{eq:DMSS}
\ea
which is $1$ or $-1$.
Symmetries both restrict and help realize MSSs.
We assume that the spin transforms according to the magnetic space group (MSG) $\cM$~\cite{Bradley1968,BradleyCracknell1972,Litvin2013}.
First, a nonzero skyrmion charge requires that the little group $\cM_{\kst}$ contains no unitary or antiunitary operation with an improper spatial rotation.
Second, symmetry can force the spin to vanish at $\kst$~\cite{GosalbezMartinez2023}: this happens when the little co-group leaves no spin direction invariant, and we call such a momentum a symmetry-enforced ZSM.
Among the $122$ magnetic point groups (MPGs), $22$ satisfy both conditions.
At a symmetry-enforced ZSM, the vanishing spin condition for the NMSS is automatically met; also, $\bt = \bS_{\cD}(\kst) = \zero$ is guaranteed for the DMSS.
Additionally, the irreducible corepresentation (co-irrep) and its dimension determine whether each type of MSS can be realized~\cite{Chang2018}.
In the Supplemental Material (SM), we exhaustively enumerate the symmetry-enforced ZSMs and their compatibility with each type of MSS depending on the co-irrep, among the $327$ MSGs that describe chiral crystals.

\begin{figure}[t]
	\centering
	\includegraphics[width=\columnwidth]{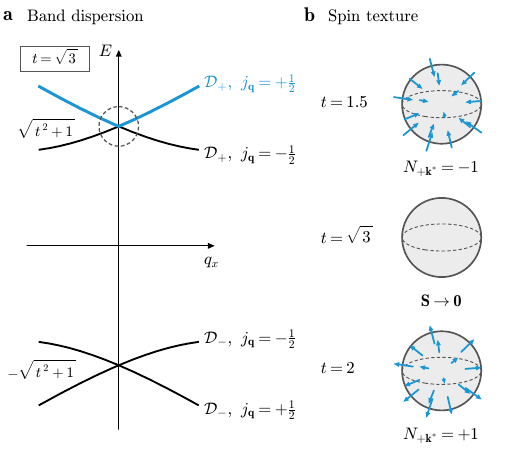}
	\caption{\textbf{Skyrmion charge reversal in the $P432$ model.}
		\textbf{a} Band dispersion of the $P432$ model in \eq{eq:p432} along $q_x$ at $t = \sqrt{3}$.
		$\Dpm$ label the two doublets at $\Gamma$, and $\jq$ is the angular momentum along $\bq$.
		The dashed circle marks the Weyl point of $\cD_+$.
		\textbf{b} Spin texture of the highest band (blue in \textbf{a}) on a small sphere around $\Gamma$, $|\bq| = 0.01$, for three values of $t$.
		Arrows show the spin on a common scale.
		The skyrmion charge $N_{+\kst}$ reverses at $t = \sqrt{3}$, where the spin vanishes as $\bq \to \zero$, while the Weyl charge is unchanged.} 
	\label{fig2}
\end{figure}

\prlsection{Independence from band topology}
\label{sec:indep}
In two-band models, the Chern number equals the skyrmion number of the (pseudo)spin texture~\cite{Qi2006,Bernevig2013}, and the two are often regarded as the same invariant~\cite{Hirayama2015,Burkov2023}.
However, we show that this identification breaks down for the spin texture of general multiband systems, meaning that the skyrmion charge introduces additional topological information to the system.
This has also been noted for the spin texture of multifold fermions~\cite{Lin2022}, and for the skyrmion number defined using the (pseudo)spin texture of the ground state of gapped systems~\cite{Cook2023,Liu2023}.
The first example is the NMSS: since the band is nondegenerate at $\kst$, its wave function is smooth there and carries no Weyl charge.
Thus, the existence of an NMSS demonstrates that the two topologies are fundamentally different.
In the SM, we show a model that indeed hosts NMSSs at a symmetry-enforced ZSM.
The second example concerns the DMSS: in a 2-band system formed by a pure spin doublet~\cite{He2021}, $\sD = \frac{\hbar}{2} \id$ dictates that the Chern numbers of the upper and lower bands are related to their skyrmion charges by a minus sign~\cite{Chang2018}.
However, in multiband systems, $\sD$ can change due to orbital mixing~\cite{Lin2022}.
As a result, the skyrmion charge can be tuned while keeping the Weyl topology invariant.
Using a basis whose spin textures were studied in Ref.~\cite{Lin2022}, we demonstrate this with a 4-band $\kp$ Hamiltonian constructed at the $\Gamma$ point of the unitary space group $P432$, which hosts a symmetry-enforced ZSM.
$P432$ is generated by $C_{4z}$ and $C_{3;111}$, a four-fold rotation about the $z$ axis and a three-fold rotation about the $[111]$ direction, respectively.
We use the basis of angular momentum eigenstates~\cite{Winkler2003} $(\ket{s,\jz = \hf}, \ket{s, \jz = -\hf}, \ket{p, \jz = \hf}, \ket{p, \jz = -\hf})$, where $\ket{s, \jz = \hf (-\hf)} = \ket{s} \otimes \ket{\ua (\da)}$ and
\ba
\ket{p, \jz = \hf (-\hf)} = \frac{i}{\sqrt{3}} \sum_\mu \ket{p_\mu} \otimes \sg_\mu \ket{\ua (\da)}.
\ea
Here, $\ua, \da$ label spin-$z$ eigenstates and $\jz = \pm \hf$ is the $z$ component of the total angular momentum.
We denote the Pauli matrices acting on the orbital and angular momentum degrees of freedom as $\rho$ and $\kappa$, respectively.
Then, the generators are represented by
\ba
U_{C_{4z}} = \id \otimes e^{\frac{-i \pi \kappa_z}{4}},
\quad
U_{C_{3;111}} = \id \otimes e^{\frac{-i \pi (\kappa_x+\kappa_y+\kappa_z)}{3\sqrt{3}}}.
\ea
The spin operator $\bS = \hf \id \otimes \bs{\sg}$ is represented by $\left( \frac{1}{6} + \frac{\rho_z}{3} \right) \otimes \bkappa$, where we set $\hbar = 1$.
For $\jz=+1/2$, the $s$ and $p_{1/2}$ states thus carry opposite spin projections, $+1/2$ and $-1/6$.
Mixing them can reverse the spin at fixed angular momentum.
Consider the following $\kp$ Hamiltonian
\ba
H(\bq) = (-\rho_z + t \rho_x) \otimes \id + \frac{\rho_x + \rho_y}{2}  \otimes \bkappa \cdot \bq,
\label{eq:p432}
\ea
which has a single tuning parameter $t > 0$.
Since the angular momentum dependence only lies in the second part, we can exactly solve this Hamiltonian by projecting onto the subspaces with $\ket{\jq = \hf(-\hf)}$, whose angular momentum is parallel (antiparallel) to $\bq$.
The energy eigenvalues are given by $E_{\Dpm, \jq} = \pm \sqrt{t^2 + 1 + 2 t \jq q + q^2/2}$, which form two linear Weyl crossings at $\Gamma$  at energies $E_{\Dpm, \jq} = \pm \sqrt{t^2 + 1}$ (see \fig{fig2}\textbf{a}).
Using the projector onto each band $P_{\Dpm, \jq} = \left(\hf \pm \frac{(\jq q + t, \jq q, -1) \cdot \bs{\rho}}{2 |E_{\Dpm, \jq}|} \right) \otimes \left(\hf + \jq \bkappa \cdot \hat{\bq} \right)$, the spin textures are exactly given by
\ba
\bS_{\Dpm, \jq} = \left( \frac{1}{6} \mp \frac{1}{3 |E_{\Dpm, \jq}|} \right) \sgn \jq~\hat{\bq}.
\ea
This shows that the skyrmion number of the bands in the upper doublet is reversed when $E_{\cD_+}$ passes 2, i.e., at $t = \sqrt{3}$ (see \fig{fig2}\textbf{b}), where the spin texture vanishes as $\bq \to \zero$.
However, the Weyl charge is invariant during the process: the gap between the upper and lower doublets ($2 \sqrt{t^2+1}$) stays open, and the two bands of $\cD_+$ remain split away from $\Gamma$, since $\det v_{\cD_+ \Gamma} > 0$ for every $t > 0$ (see SM).
As the skyrmion topology can be decoupled from the band topology, it cannot be fully characterized through the existing theories on bulk-boundary correspondence.
Nevertheless, since the MSS is topologically protected, it is natural to ask whether a robust response can be attributed to it.
In the next section, we present the skyrmion-Edelstein correspondence (SEC) as an analog of the bulk-boundary correspondence of stable topological insulators.

\prlsection{Skyrmion-Edelstein correspondence}
\label{sec:SEC}
The Edelstein spin density is the bulk spin density $\bstot(\bE) = \delta \expv{\bb{S}_{tot}}(\bE)/V$ induced by an electric field $\bE$, where $V$ is the sample volume~\cite{Furukawa2017,Furukawa2021}.
Within the linear response regime, it is described by the spin Edelstein susceptibility tensor $\chi^{\mu\nu} \equiv \frac{\der \stot^\mu}{\der E_\nu}|_{\bE = \zero}$ through $\bstot(\bE) = \chi \bE + O(|\bE|^2)$, where $\mu, \nu = (x,y,z)$ indicate orthogonal directions.
On a surface of constant $|\bE|$, its direction $\bshat(\bE)$ defines a skyrmion number of its own, which we call the Edelstein skyrmion number $\nE$ (\fig{fig1}\textbf{b} and \textbf{d}); we refer to the topology it characterizes as the Edelstein topology.
We say that an Edelstein effect is topological when $\nE \neq 0$ for small $|\bE|$.
In linear response, a nonsingular $\chi$ maps a sphere of electric fields of fixed magnitude onto an ellipsoid centered at the origin.
Thus, by rotating the electric field, one can orient the induced spin density in any desired direction.
The orientation of this mapping is determined by the sign of $\det\chi$, yielding $\nE = \sdet \chi = \pm 1$.
We note that the Edelstein topology may exist for any metallic chiral crystal, since $\chi$ is generically nonsingular without fine-tuning~\cite{Tenzin2023}.
However, it is an unconstrained quantity that depends on the details of the metal~\cite{Tenzin2023}, with no clear microscopic interpretation.
We now show that $\nE$ is directly given by the skyrmion topology when the FS consists of a single small pocket enclosing either type of MSS, and present a multi-pocket extension in the next section.
We evaluate the Edelstein susceptibility using semiclassical Boltzmann theory~\cite{KohnLuttinger1957,AshcroftMermin1976,CohenLouie2016,Culcer2017,He2021,Tenzin2023}.
In general,
\ba
\bstot(\bE) = \sum_n \int \frac{d^3k}{(2\pi)^3} [f_n(\bk) - \fo_n(\bk)] \bS_n(\bk),
\ea
where $f_n(\bk)$ and $\fo_n(\bk)$ are the nonequilibrium and equilibrium distribution functions of the $n$-th band, respectively.
Within the relaxation time approximation, 
\ba
f_n(\bk) - \fo_n(\bk) = \frac{\tau_{n\bk} e}{\hbar} (\bE \cdot \nabla_{\bk}) f_n(\bk),
\ea
where we take $e > 0$.
We consider a single Fermi pocket $\cP$ that encloses a single MSS at $\kst$ and is small enough that the leading-order textures above hold on it; we refer to this as the small-pocket condition.
We assume that the relaxation time is constant on the pocket, $\tau_{\cP} = \tau_{n\bk} > 0$, and define $\aP = \frac{\tau_{\cP} e}{(2\pi)^3 \hbar}$.
Then, the spin Edelstein susceptibility from the pocket reads
\ba
\chiP^{\mu\nu} = - A_{\cP} \int d^3q~ \frac{\der S_n^\mu (\bq)}{\der{q_\nu}} \fo_n(\bq),
~\text{where}~
\bq = \bk - \kst.
\label{eq:chi}
\ea
As we work with a flat metric, the upper and lower positions of spatial indices do not carry meaning, and are chosen for notational simplicity.
Setting $T = 0$ K, \eq{eq:chi} reduces to
\ba
\chiP^{\mu \nu} = \eP \aP \int_{\iP} d^3q~ \frac{\der S_n^\mu (\bq)}{\der{q_\nu}},
\ea
where $\iP$ is the interior of $\cP$, and $\eP = 1~(-1)$ when $\cP$ is a hole (electron) pocket.
For a simple NMSS, we find
\ba
\chiP \approx \eP \aP \vP \mink,
\ea
where $\vP$ is the volume of $\iP$.
For the Weyl-like DMSS, the spin Edelstein susceptibility for the pockets of the upper ($+$) and lower ($-$) bands evaluates to
\ba
\chiP \approx \pm \eP \aP \sD^T \kP \frac{\vD}{|\det \vD|},
\ea
where $\kP \succ 0$ is a positive definite tensor
\ba
\kP = \int_{\vD \iP} d^3p~ \frac{\id - \bphat \bphat^T}{|\bp|}
\quad \text{where} \quad \bp = \vD \bq.
\ea
This generalizes the spin response obtained in Ref.~\cite{He2021}.
For both MSSs, $\chiP$ is nonsingular.
Under the small-pocket condition, the skyrmion number of the pocket, $\nsk(\cP)$, equals the skyrmion charge of the enclosed MSS.
Combining this with \eq{eq:NMSS} and \eq{eq:DMSS}, we obtain the single-pocket SEC
\ba
\nE(\cP) = \eP \nsk(\cP)
\ea
where $\nE(\cP)$ is the Edelstein skyrmion number from the single Fermi pocket $\cP$.
\fig{fig1} illustrates this relation for a hole pocket and an electron pocket with the same spin texture, where the pocket label $\cP$ is dropped.
Note that for the Weyl-like DMSS, the upper and lower bands in the doublet have opposite $\eP$ and $\nsk(\cP)$ simultaneously, so $\nE(\cP)$ does not depend on whether the Fermi level is above or below the MSS.
We remark that $\nE(\cP)$ and $\nsk(\cP)$ obey different constraints, and the small-pocket condition is what gives the correspondence.
As the pocket deforms smoothly, $\nsk(\cP)$ can change only if the spin vanishes or the band becomes degenerate somewhere on the pocket.
However, a transition in $\nE(\cP)$ requires $\det \chiP$ to vanish, which depends on various microscopic details of the system.
Thus, doping away from the MSS can break the SEC for large Fermi pockets.
On the other hand, within the small-pocket condition, causing a transition in $\nsk(\cP)$ either by varying the Fermi level across the Weyl point or deforming the Hamiltonian preserves the SEC.
Thus, the small-pocket condition ensures that the bulk response is governed by the local MSSs.
For model calculations including the $P432$ model in \eq{eq:p432}, see the SM.
%

\prlsection{Multi-pocket stability}
\label{sec:stability}
We now turn to the more realistic situation where the FS consists of multiple small pockets $\cP_i$~\cite{Tenzin2023}, each containing a single MSS at $\kst_i$.
Note that this includes the case where pockets from different bands contain MSSs at the same momentum.
Apart from the obvious case where multiple pockets arise accidentally, there are two fundamental obstructions to having a single-pocket FS: symmetry and topology.
On the symmetry side, when $\kst_i$ belongs to a nontrivial momentum star, symmetry-related Fermi pockets must exist.
On the topology side, due to the Nielsen-Ninomiya theorem~\cite{NielsenNinomiya1981a,NielsenNinomiya1981b}, a Weyl-like DMSS must be accompanied by additional Weyl points so that the total Weyl charge between any two bands vanishes within the Brillouin zone (BZ)~\cite{Burkov2023}.
This in turn implies the existence of Fermi pockets that need not be related by symmetry.
Crucially, individual pockets having an identical Edelstein skyrmion number does not imply a total response that preserves the topology.
For example, consider an FS composed of pockets $\cP_1$ and $\cP_2$, with individual pocket tensors $\chi_{\cP_1} = \diag (1,1,-2)$ and $\chi_{\cP_2} = \diag (1,-2,1)$.
Although $\nE(\cP_1) = \nE(\cP_2) = -1$, the total response $\chi = \chi_{\cP_1} + \chi_{\cP_2} = \diag (2,-1,-1)$ has topology $\nE = 1$.
For this reason, we present three stability criteria: sufficient conditions under which $\nE(\cP_1) = \nE(\cP_2) = \dots$ implies the multi-pocket SEC $\nE = \nE(\cP_i)$ for all $\cP_i$.
Note that these are stronger than what is necessary: depending on the detailed pocket tensors, the multi-pocket SEC can hold even when none of them is met.
We assume MSG symmetries and denote by $L$ the matrix group obtained by taking the spatial rotation part of every unitary and antiunitary element of the MSG.
Throughout, we require that $L$ contains only proper rotations, since an improper rotation enforces $\det \chi = 0$~\cite{Birss1964,Zelezny2017,Tenzin2023} and the Edelstein topology is undefined to linear order.
This restricts the stability criteria to $327$ of the $1651$ MSGs~\cite{Litvin2013}.
\textit{First stability criterion.}
Consider an FS generated by the symmetric copies of a single pocket $\cP_1$, and denote by $L_{\kst_i}$ the counterpart of $L$ obtained from the little group of $\kst_i$.
As $L$ contains only proper rotations, $\nE(\cP_i)$ are automatically identical to each other.
Note that this cannot happen for DMSSs, since the Weyl charge is identical for all proper-symmetry-related pockets, which requires at least one non-symmetry-related pocket to appear due to the Nielsen-Ninomiya theorem.
We denote $\cC(\mc{L}) = \{X \in \mbb{R}_{3 \times 3}: [X,\Og] = 0, ^\forall \Og \in \mc{L} \}$ as the centralizer of a matrix group $\mc{L} \subset O(3)$; this describes the subspace of Edelstein susceptibility tensors invariant under $\mc{L}$~\cite{Seemann2015,Zelezny2017,Gallego2019}.
In particular, $\chi \in \cC(L)$ and $\chi_{\cP_i} \in \cC(L_{\kst_i})$.
Under the given conditions, the first stability criterion states: $\nE = \nE(\cP_i)$ holds for every nonsingular pocket tensor allowed by symmetry if and only if $\cC(L) = \cC(L_{\kst_1})$.
We find that $140$ of the $327$ MSGs host a symmetry-enforced ZSM with a 1D co-irrep, compatible with the first stability criterion (see SM for details).
Table~\ref{tab:msg} lists the space group numbers for type-I (no time-reversal) and type-II (full time-reversal) MSGs compatible with this criterion.
%
\begin{table}[t]
\caption{\textbf{Space groups compatible with the first stability criterion.}
Space group numbers of the type-I (no time-reversal symmetry) and type-II (time-reversal symmetric) MSGs that host a symmetry-enforced ZSM with a 1D co-irrep at a momentum $\kst$ with $\cC(L) = \cC(L_{\kst})$.}
\label{tab:msg}
\begin{ruledtabular}
\begin{tabular}{ll}
MSG type & Space group numbers \\
\noalign{\vskip 1.5pt}\hline\noalign{\vskip 1.5pt}
I & 17--20, 24, 91, 92, 95, 96, 149--155, \\
 & 177--182, 198, 199, 212--214 \\
II & 24, 80, 98, 150, 152, 154, 168--173, \\
 & 177--182, 199, 214 \\
\end{tabular}
\end{ruledtabular}
\end{table}

%
\textit{Second stability criterion.}
Here, we consider the case where the FS is not fully symmetry-generated from a single pocket; yet, symmetry still provides a sufficient condition for multi-pocket stability.
Assuming $\nE(\cP_i)$ are all identical, the total response preserves the individual pocket topology if $L_{\kst_i} \in \{T = 23, O = 432\}$ for all $\kst_i$.
This is because the cubic symmetries $T, O$ cause the pocket responses to be proportional to the identity matrix~\cite{He2021}.
In the SM, we present a tight-binding model within type-I MSG $197$ ($I23$) that exhibits the multi-pocket SEC due to the second stability criterion, and list the high-symmetry momenta with cubic symmetries.
\textit{Third stability criterion.}
We finally turn to the case where symmetry does not provide enough useful information; that is, when the first two stability criteria fail.
The third stability criterion states that, assuming $\nE(\cP_i)$ are all identical, $\nE = \nE(\cP_i)$ if the pocket tensors $\chi_{\cP_i}$ are all positive definite or all negative definite.
This is because the sum of definite tensors is again a definite tensor with the same sign.
%

\prlsection{Discussion}
\label{sec:disc}
In summary, we showed that MSSs carry topological information distinct from Bloch wave function topology, and presented the conditions where MSSs determine the topology of the Edelstein spin density.
We focused on two special spin textures: simple zeros (NMSS) and Weyl-like crossings (DMSS).
While these are representative classes of MSSs, more complex spin textures and band structures can host MSSs~\cite{Lin2022}.
In such cases, however, we are not aware of a simple mathematical relation between the closed-form spin texture and its skyrmion number.
Identifying the response from the MSS requires another step; we leave this for future work.
Another natural extension is the orbital magnetic moment~\cite{Xiao2010}, which also contributes to the current-induced magnetization~\cite{Yoda2015,Ma2015,Zhong2016,Yoda2018,Tsirkin2018,Sahin2018,He2021,Furukawa2021}: its texture on the FS carries a skyrmion number of its own, and whether an analogous correspondence holds is an open question.
Let us comment on the approximation used in this work.
We obtained the SEC via semiclassical Boltzmann theory under the constant relaxation time approximation~\cite{He2021}.
We can understand this with quantum linear response theory~\cite{Kubo1957} as follows.
Within the length gauge, the electric field couples to the noninteracting Hamiltonian as $e \br \cdot \bE e^{\ep t}~(\ep > 0)$, and the total response consists of intraband and interband parts~\cite{Blount1962,AversaSipe1995,SinhaBradlyn2026,Bradlyn2026}.
Identifying $1/\ep$ as the relaxation time $\tau$, the intraband part reduces to the Boltzmann result; thus, the SEC is valid when the intraband response is the dominant contribution.
This is justified in the clean limit (relative to the pocket size), where $\hbar/\tau$ is much smaller than the energy gap to other bands on $\bk \in \cup_i \cP_i$.
When this does not hold, interband responses may affect the total response~\cite{Culcer2017,Zelezny2017}.
Whether the SEC survives in such a system depends on its microscopic details such as the scattering potential.
Finally, we propose trigonal Te~\cite{Vorobev1979,Shalygin2012,Hirayama2015,Tsirkin2018,Sahin2018,Sakano2020,Gatti2020,Furukawa2017,Furukawa2021,Calavalle2022,Tenzin2023}, which has type-II MSG 152 or 154~\cite{Asendorf1957}, as a candidate material for the SEC.
Over a range of hydrostatic pressures, its valence-band maxima, which are nondegenerate, are reported to lie at the high-symmetry points $H$ and $H'$~\cite{Anzin1971,Ideue2019,Oliveira2021}.
Upon hole doping, it is expected that the FS consists of small closed pockets $\cP_{H}$ and $\cP_{H'}$, with no other pocket throughout the BZ.
These points are symmetry-enforced ZSMs that are related through time-reversal symmetry, and obey the first stability criterion.
Both spin and velocity change sign under time reversal, so the two pockets contribute equally to the intraband spin response.
Therefore, we expect that this system is a prime candidate for realizing the multi-pocket SEC.
%


\begin{acknowledgments}
J.K. and T.O. were supported by the Pioneer Project for Future-Oriented Convergence Technology (Challenge Type, RS-2024-00416976) and the Basic Science Research Program (RS-2025-16065011) through the National Research Foundation of Korea (NRF), funded by the Ministry of Science and ICT of the Korean government.
T.O. was also supported by the Basic Science Research Program (RS-2026-25470523) and the Nano \& Material Technology Development Program (RS-2026-25607606) through the NRF, both funded by the Ministry of Science and ICT of the Korean government.
This research was supported by G-LAMP Program of the National Research Foundation of Korea (NRF) grant funded by the Ministry of Education (No. RS-2025-25441317).
S. H. L. was supported by the Texas Quantum Institute Postdoctoral Fellowship.
\end{acknowledgments}

\bibliography{Refs.bib}

\let\addcontentsline\oldaddcontentsline

\clearpage
\onecolumngrid
\begin{center}
\textbf{\large Supplemental Material for ``\ourtitle"}
\end{center}
\setcounter{section}{0}
\setcounter{figure}{0}
\setcounter{equation}{0}
\setcounter{table}{0}
\renewcommand{\thefigure}{S\arabic{figure}}
\renewcommand{\theequation}{S\arabic{equation}}
\renewcommand{\thesection}{S\arabic{section}}
\renewcommand{\thetable}{S\arabic{table}}
\tableofcontents
\hfill \\
\onecolumngrid

In this Supplemental Material, we provide the models and the table referred to in the main text.
We set $\hbar = 1$, and $\eP$, $\aP$, $\vP$, $\chiP$ and $\nE(\cP)$ are defined as in the main text.

\section{A model with NMSSs at a symmetry-enforced ZSM}
\label{app:p312}
%
We consider the $\Gamma$ point of the type-I MSG $149.21$ ($P312$).
Its little co-group is $32$, so $\Gamma$ is a symmetry-enforced ZSM with 1D co-irreps (Table~\ref{tab:zsmI}).
We take an orbital doublet $(\ket{\om}, \ket{\om^*})$ with $C_{3z}$ eigenvalues $\om = e^{2\pi i/3}$ and $\om^*$, together with spin $\hf$, in the basis $(\ket{\om,\ua}, \ket{\om,\da}, \ket{\om^*,\ua}, \ket{\om^*,\da})$.
The Pauli matrices $\rho$ and $\sg$ act on the orbital and spin degrees of freedom, and $\bS = \hf \id \otimes \bs{\sg}$.
We take the primitive lattice vectors $\bba_1 = a (1, 0, 0)$, $\bba_2 = a (-\hf, \frac{\sqrt{3}}{2}, 0)$ and $\bba_3 = c (0, 0, 1)$.
The little co-group is generated by the threefold rotation $C_{3z}$ about $\bba_3$ and the twofold rotation $C_2'$ about $2 \bba_1 + \bba_2 \parallel (\cos\frac{\pi}{6}, \sin\frac{\pi}{6}, 0)$, which are represented by
\ba
U_{C_{3z}} = \bpm \om & 0 \\ 0 & \om^* \epm \otimes e^{-\frac{i \pi \sg_z}{3}},
\quad
U_{C_2'} = \bpm 0 & \om^* \\ \om & 0 \epm \otimes \bpm 0 & e^{\frac{4 \pi i}{3}} \\ e^{-\frac{i \pi}{3}} & 0 \epm.
\ea
We use the $\kp$ Hamiltonian
\ba
H(\bq) = v_4 (1 + \ld q_\parallel^2) \frac{\rho_x \sg_y - \rho_y \sg_x}{2}
+ v_1 q_z \frac{\rho_z - \sg_z}{2}
+ u q_z \frac{\rho_z + \sg_z}{2}
+ v_2 \left[ (i q_x + q_y) \rho_+ + \mrm{h.c.} \right],
\label{eq:p312}
\ea
where $\rho_+ = (\rho_x + i \rho_y)/2$ and $q_\parallel^2 = q_x^2 + q_y^2$.
It satisfies $U_g H(\bq) U_g^\dg = H(\Og \bq)$ for $g = C_{3z}$ and $C_2'$, where $\Og$ is the $3 \times 3$ rotation matrix of $g$.
We set $v_1 = v_2 = v_4 = 1$, $u = 0.1$ and $\ld = 4$, so that energies are in units of $v_4$ and momenta in units of $v_4 / v_2$.
%

\begin{table}[b]
	\caption{\textbf{Pocket response of the $P312$ model.}
		$|E_F - E_n(\Gamma)|$ is the distance of the Fermi level from the band edge.
		The pocket tensors are diagonal.}
	\label{tab:p312}
	\begin{ruledtabular}
	\begin{tabular}{cccccc}
		Band & $|E_F - E_n(\Gamma)|$ & $\eP$ & $\nsk(\cP)$ & $\chiP / (\eP \aP \vP)$ & $\nE(\cP)$ \\
		\noalign{\vskip 1.5pt}\hline\noalign{\vskip 1.5pt}
		4 & $0.05$ & $-1$ & $-1$ & $\diag(0.94, 0.94, -0.48)$ & $1$ \\
		4 & $0.005$ & $-1$ & $-1$ & $\diag(0.99, 0.99, -0.50)$ & $1$ \\
		1 & $0.05$ & $1$ & $1$ & $\diag(0.94, 0.94, 0.48)$ & $1$ \\
		1 & $0.005$ & $1$ & $1$ & $\diag(0.99, 0.99, 0.50)$ & $1$ \\
	\end{tabular}
	\end{ruledtabular}
\end{table}

%
We number the bands from the bottom.
At $\Gamma$, the energies are $-v_4$ (band 1), $0$ (bands 2 and 3) and $v_4$ (band 4).
Bands 1 and 4 are nondegenerate at $\Gamma$, where they have a maximum and a minimum, respectively.
To linear order, their spin textures are $\bS_n(\bq) \approx \mi_{n\Gamma} \bq$ with
\ba
\mi_{4\Gamma} = \diag \left( \frac{v_2}{v_4}, \frac{v_2}{v_4}, -\frac{v_1}{2 v_4} \right),
\quad
\mi_{1\Gamma} = \diag \left( \frac{v_2}{v_4}, \frac{v_2}{v_4}, \frac{v_1}{2 v_4} \right).
\ea
Both are NMSSs, with skyrmion charges $N_{4\Gamma} = -1$ and $N_{1\Gamma} = 1$.
As both bands are nondegenerate at $\Gamma$, neither carries a Weyl charge there.
Table~\ref{tab:p312} shows the response of the electron pocket of band 4 and of the hole pocket of band 1.
In both cases $\nE(\cP) = \eP \nsk(\cP) = 1$, and $\chiP / (\eP \aP \vP)$ approaches $\mi_{n\Gamma}$ as the pocket shrinks, as stated in the main text.
In these units, the FS consists of this pocket alone for $|\bq| < 6$.
%

\section{Pocket response of the $P432$ model}
\label{app:p432}
%
We evaluate the pocket response of the model in \eq{eq:p432} of the main text.
At $\Gamma$, the upper doublet $\cD_+$ has $s_{\cD_+ \Gamma} = \left( \frac{1}{6} - \frac{1}{3 E_{\cD_+}} \right) \id$ and $v_{\cD_+ \Gamma} = \frac{t}{2 E_{\cD_+}} \id$, where $E_{\cD_+} = \sqrt{t^2 + 1}$.
Thus, $\det v_{\cD_+ \Gamma} > 0$ for every $t > 0$, while $\det s_{\cD_+ \Gamma}$ changes sign at $t = \sqrt{3}$.
We place the Fermi level at $E_F = E_{\cD_+} + \delta$ with small $|\delta|$.
For $\delta > 0$, this gives a spherical electron pocket of the upper band of $\cD_+$ ($\jq = \hf$); for $\delta < 0$, a spherical hole pocket of its lower band ($\jq = -\hf$).
From the exact dispersion, the pocket radius is
\ba
q_{\cP} = \left| \sqrt{t^2 + 2 (E_F^2 - E_{\cD_+}^2)} - t \right|.
\ea
On the pocket, the exact spin texture of the main text is $\bS = \sgn \jq \left( \frac{1}{6} - \frac{1}{3 E_F} \right) \hat{\bq}$, which gives
\ba
\nsk(\cP) = \sgn \left[ \jq (E_F - 2) \right],
\quad
\chiP = \eP \aP \vP \frac{\sgn \jq}{q_{\cP}} \left( \frac{1}{6} - \frac{1}{3 E_F} \right) \id.
\label{eq:p432chi}
\ea
Since $\eP = -1$ for $\jq = \hf$ and $\eP = 1$ for $\jq = -\hf$, we find $\nE(\cP) = \eP \nsk(\cP) = -\sgn(E_F - 2)$ on both sides of the Weyl point.
As $t$ increases, $\nsk(\cP)$ and $\nE(\cP)$ reverse together at $E_F = 2$, that is, at $t = \sqrt{(2 - \delta)^2 - 1}$, which tends to $\sqrt{3}$ as $\delta \to 0$.
The Weyl charge $C_{\cD_+ \Gamma} = 1$ does not change.
Table~\ref{tab:p432} lists the values for $\delta = \pm 0.02$.
The linear model has a second, much larger Fermi pocket of the same doublet at $q = t + \sqrt{t^2 + 2 (E_F^2 - E_{\cD_+}^2)} \approx 2t$, which is $44$ to $112$ pocket radii away for the parameters of Table~\ref{tab:p432}.
It lies outside the range of the $\kp$ expansion, and Table~\ref{tab:p432} gives the response of the pocket alone.
%
%
\begin{table}[h]
\caption{\textbf{Pocket response of the $P432$ model at $E_F = E_{\cD_+} + \delta$.}
The pocket tensor is $\chiP = c\, \aP \vP \id$, and the column $c$ lists the coefficient from \eq{eq:p432chi}.}
\label{tab:p432}
\begin{ruledtabular}
\begin{tabular}{cccccccc}
$t$ & $E_{\cD_+}$ & $\delta$ & $\eP$ & $q_{\cP}$ & $\nsk(\cP)$ & $c$ & $\nE(\cP)$ \\
\noalign{\vskip 1.5pt}\hline\noalign{\vskip 1.5pt}
$1.2$ & $1.562$ & $0.02$ & $-1$ & $0.0513$ & $-1$ & $0.858$ & $1$ \\
 & & $-0.02$ & $1$ & $0.0529$ & $1$ & $0.936$ & $1$ \\
$1.6$ & $1.887$ & $0.02$ & $-1$ & $0.0467$ & $-1$ & $0.174$ & $1$ \\
 & & $-0.02$ & $1$ & $0.0476$ & $1$ & $0.250$ & $1$ \\
$1.9$ & $2.147$ & $0.02$ & $-1$ & $0.0449$ & $1$ & $-0.286$ & $-1$ \\
 & & $-0.02$ & $1$ & $0.0455$ & $-1$ & $-0.219$ & $-1$ \\
$2.4$ & $2.600$ & $0.02$ & $-1$ & $0.0431$ & $1$ & $-0.915$ & $-1$ \\
 & & $-0.02$ & $1$ & $0.0436$ & $-1$ & $-0.860$ & $-1$ \\
\end{tabular}
\end{ruledtabular}
\end{table}

\section{Tight-binding model in the MSG $197.7$ ($I23$)}
\label{app:i23}
%
We consider the body-centered cubic lattice with one site per primitive cell, carrying $s$, $p_x$, $p_y$ and $p_z$ orbitals with spin $\hf$.
A rotation $O_g$ by an angle $\phi$ about $\bnhat$ is represented by $D_g = (1 \oplus O_g) \otimes e^{-i \phi \bnhat \cdot \bs{\sg} / 2}$, and the spin operator is $\bS = \hf \id_4 \otimes \bs{\sg}$.
The Hamiltonian is
\ba
H(\bk) = \sum_{\bb L} T(\bb L) e^{-i \bk \cdot \bb L},
\quad
T(O_g \bb L) = D_g T(\bb L) D_g^\dg,
\quad
T(-\bb L) = T(\bb L)^\dg,
\label{eq:i23}
\ea
where $\bb L$ runs over $\zero$, the eight nearest-neighbor vectors $(\pm\hf, \pm\hf, \pm\hf)$ and the six second-neighbor vectors $(\pm 1, 0, 0)$, $(0, \pm 1, 0)$, $(0, 0, \pm 1)$, in units of the cubic lattice constant, and $O_g$ runs over the $12$ rotations of the point group $23$.
All hopping matrices follow from $T(\zero)$, $T(\hf, \hf, \hf)$ and $T(1, 0, 0)$ through \eq{eq:i23}.
These three matrices are listed at the end of this section, in the basis $(s\ua, s\da, p_x\ua, p_x\da, p_y\ua, p_y\da, p_z\ua, p_z\da)$.
Their entries were found by a numerical search among the hoppings allowed by symmetry, and are given to five decimal places.
The model has no time-reversal symmetry, and its bands are nondegenerate at generic momenta.
The little co-group is $23$ at $\Gamma = (0,0,0)$, $H = (2\pi, 0, 0)$, $P = (\pi, \pi, \pi)$ and $P' = (-\pi, -\pi, -\pi)$, where the eight bands form four doublets.
Bands are numbered from the bottom, and momenta are given in units of the inverse cubic lattice constant.
Bands 3 and 4 form a Weyl-like doublet at each of these momenta, with $\sD = s\, \id$ and $\vD = v\, \id$ (Table~\ref{tab:i23}).
The four Weyl charges add up to zero, while every pocket has $\nE(\cP) = -\sgn (s v) = 1$.
%
\begin{table}[h]
\caption{\textbf{Weyl-like doublets of bands 3 and 4 in the $I23$ model.}
$\Ed$ is the energy of the doublet, $\sD = s\, \id$, $\vD = v\, \id$ and $\Cd = \sgn v$.}
\label{tab:i23}
\begin{ruledtabular}
\begin{tabular}{cccccc}
$\kst$ & $\Ed$ & $s$ & $v$ & $\Cd$ & $\nE(\cP)$ \\
\noalign{\vskip 1.5pt}\hline\noalign{\vskip 1.5pt}
$\Gamma$ & $-0.3725$ & $0.199$ & $-0.388$ & $-1$ & $1$ \\
$H$ & $-0.3063$ & $-0.062$ & $0.308$ & $1$ & $1$ \\
$P$ & $-0.3291$ & $-0.141$ & $0.360$ & $1$ & $1$ \\
$P'$ & $-0.3644$ & $0.269$ & $-0.292$ & $-1$ & $1$ \\
\end{tabular}
\end{ruledtabular}
\end{table}

\begin{figure}[h]
\centering
\includegraphics[width=0.8\linewidth]{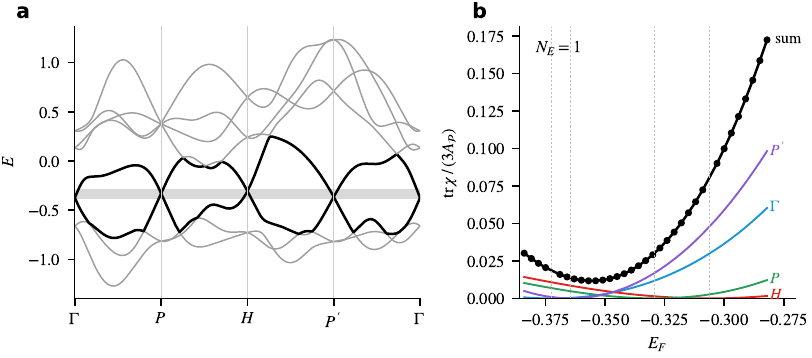}
\caption{\textbf{Multi-pocket SEC in the $I23$ model.}
\textbf{a} The eight bands along $\Gamma$--$P$--$H$--$P'$--$\Gamma$.
Bands 3 and 4 are shown in black, and the gray strip marks the window $-0.386 < E_F < -0.280$.
\textbf{b} $\mrm{tr} \chi / (3 \aP)$ against the Fermi level $E_F$.
Colored lines: the four pockets, labeled by their momenta.
Black line with circles: their sum.
The dashed vertical lines mark the energies of the four Weyl points.
All four contributions are positive, so that $\nE = 1$ throughout.}
\label{fig:i23}
\end{figure}

%
For $-0.386 < E_F < -0.280$, the FS consists of four pockets around $\Gamma$, $H$, $P$ and $P'$, and of nothing else (\fig{fig:i23}\textbf{a}).
As all four little co-groups are cubic, each pocket tensor is proportional to the identity, and the second stability criterion applies.
We take the same relaxation time on the four pockets and evaluate $\chi = \sum_i \chi_{\cP_i}$ at $33$ Fermi levels in this window.
We find $\nE = 1$ at all of them: below the four Weyl points (four hole pockets), between them (electron and hole pockets together) and above them (four electron pockets), as shown in \fig{fig:i23}\textbf{b}.
Thus, the multi-pocket SEC holds although the FS encloses Weyl points of opposite charge.
%
%

%
The three generating hopping matrices of \eq{eq:i23} are
\ba
\mrm{Re}\, T(0,0,0) = \scalebox{0.8}{$\bpm
0.17945 & 0 & 0 & {-}0.06849 & 0 & {-}0.07173 & {-}0.06849 & 0 \\
0 & 0.17945 & {-}0.06849 & 0 & 0.07173 & 0 & 0 & 0.06849 \\
0 & {-}0.06849 & {-}0.08989 & 0 & 0.06224 & 0 & 0 & {-}0.01819 \\
{-}0.06849 & 0 & 0 & {-}0.08989 & 0 & {-}0.06224 & 0.01819 & 0 \\
0 & 0.07173 & 0.06224 & 0 & {-}0.08989 & 0 & 0 & 0.06224 \\
{-}0.07173 & 0 & 0 & {-}0.06224 & 0 & {-}0.08989 & 0.06224 & 0 \\
{-}0.06849 & 0 & 0 & 0.01819 & 0 & 0.06224 & {-}0.08989 & 0 \\
0 & 0.06849 & {-}0.01819 & 0 & 0.06224 & 0 & 0 & {-}0.08989
\epm$},
\ea
\ba
\mrm{Im}\, T(0,0,0) = \scalebox{0.8}{$\bpm
0 & 0 & 0 & {-}0.07173 & 0 & 0.06849 & {-}0.07173 & 0 \\
0 & 0 & {-}0.07173 & 0 & {-}0.06849 & 0 & 0 & 0.07173 \\
0 & 0.07173 & 0 & 0 & 0.01819 & 0 & 0 & {-}0.06224 \\
0.07173 & 0 & 0 & 0 & 0 & {-}0.01819 & 0.06224 & 0 \\
0 & 0.06849 & {-}0.01819 & 0 & 0 & 0 & 0 & 0.01819 \\
{-}0.06849 & 0 & 0 & 0.01819 & 0 & 0 & 0.01819 & 0 \\
0.07173 & 0 & 0 & {-}0.06224 & 0 & {-}0.01819 & 0 & 0 \\
0 & {-}0.07173 & 0.06224 & 0 & {-}0.01819 & 0 & 0 & 0
\epm$},
\ea
\ba
\mrm{Re}\, T(\hf, \hf, \hf) = \scalebox{0.8}{$\bpm
0.01099 & 0.06465 & 0.06688 & 0.05573 & 0.05448 & {-}0.01877 & 0.08803 & 0.01708 \\
0.03732 & {-}0.09098 & 0.00547 & 0.04797 & 0.03768 & 0.06036 & {-}0.02297 & 0.02682 \\
{-}0.02451 & {-}0.00889 & 0.00114 & {-}0.02134 & {-}0.06674 & 0.03757 & 0.03367 & 0.06746 \\
0.00888 & {-}0.01236 & 0.05652 & 0.00693 & 0.06853 & 0.01208 & {-}0.04959 & {-}0.02981 \\
{-}0.01882 & {-}0.01211 & {-}0.02855 & 0.04297 & {-}0.04260 & {-}0.00504 & {-}0.02278 & {-}0.09306 \\
{-}0.00004 & {-}0.01805 & 0.02052 & 0.03241 & {-}0.00075 & 0.05067 & 0.01424 & {-}0.03188 \\
{-}0.01844 & {-}0.00673 & 0.02572 & 0.06291 & 0.01087 & {-}0.10513 & 0.02163 & 0.02589 \\
0.00596 & {-}0.01843 & {-}0.05381 & {-}0.08038 & 0.04417 & {-}0.00701 & {-}0.11916 & {-}0.01355
\epm$},
\ea
\ba
\mrm{Im}\, T(\hf, \hf, \hf) = \scalebox{0.8}{$\bpm
{-}0.00809 & {-}0.03732 & 0.03489 & {-}0.02528 & 0.03999 & {-}0.01058 & {-}0.01336 & 0.01568 \\
0.06465 & {-}0.03543 & {-}0.03117 & {-}0.00517 & 0.05063 & {-}0.01027 & 0.03458 & 0.04309 \\
0.00307 & {-}0.00565 & 0.10365 & 0.04449 & {-}0.00491 & {-}0.05820 & {-}0.04572 & 0.04171 \\
{-}0.00642 & 0.01575 & {-}0.04878 & {-}0.04140 & {-}0.04910 & {-}0.12163 & {-}0.01926 & 0.10358 \\
0.00053 & {-}0.00634 & 0.08745 & {-}0.08358 & {-}0.00781 & 0.05494 & {-}0.07874 & 0.00531 \\
{-}0.00635 & 0.01829 & {-}0.06571 & {-}0.02960 & 0.09011 & 0.07006 & 0.11141 & {-}0.04779 \\
0.00338 & {-}0.00281 & {-}0.11691 & 0.02393 & 0.04015 & 0.02678 & 0.02898 & {-}0.03604 \\
{-}0.01496 & 0.01544 & {-}0.05489 & {-}0.00962 & 0.09027 & 0.01770 & {-}0.04183 & 0.03327
\epm$},
\ea
\ba
\mrm{Re}\, T(1, 0, 0) = \scalebox{0.8}{$\bpm
{-}0.00042 & 0 & 0.06662 & {-}0.05716 & {-}0.03455 & {-}0.02402 & 0.04461 & {-}0.03744 \\
0 & {-}0.00042 & {-}0.05716 & 0.06662 & 0.02402 & 0.03455 & 0.03744 & {-}0.04461 \\
{-}0.06662 & {-}0.05716 & 0.03461 & 0 & {-}0.00797 & 0.00929 & {-}0.05425 & 0.00350 \\
{-}0.05716 & {-}0.06662 & 0 & 0.03461 & {-}0.00929 & 0.00797 & {-}0.00350 & 0.05425 \\
0.03455 & 0.02402 & {-}0.00797 & 0.00929 & {-}0.02516 & 0 & {-}0.02866 & {-}0.02305 \\
{-}0.02402 & {-}0.03455 & {-}0.00929 & 0.00797 & 0 & {-}0.02516 & {-}0.02305 & {-}0.02866 \\
0.04461 & {-}0.03744 & 0.05425 & {-}0.00350 & 0.02866 & {-}0.02305 & {-}0.05538 & 0 \\
0.03744 & {-}0.04461 & 0.00350 & {-}0.05425 & {-}0.02305 & 0.02866 & 0 & {-}0.05538
\epm$},
\ea
\ba
\mrm{Im}\, T(1, 0, 0) = \scalebox{0.8}{$\bpm
0 & {-}0.04262 & 0.07429 & {-}0.01771 & {-}0.01535 & {-}0.00990 & 0.05325 & {-}0.05012 \\
{-}0.04262 & 0 & {-}0.01771 & 0.07429 & 0.00990 & 0.01535 & 0.05012 & {-}0.05325 \\
0.07429 & 0.01771 & 0 & {-}0.00916 & 0.00032 & 0.03997 & 0.00517 & 0.00013 \\
0.01771 & 0.07429 & {-}0.00916 & 0 & {-}0.03997 & {-}0.00032 & {-}0.00013 & {-}0.00517 \\
{-}0.01535 & {-}0.00990 & {-}0.00032 & {-}0.03997 & 0 & {-}0.01071 & 0.01916 & 0.00813 \\
0.00990 & 0.01535 & 0.03997 & 0.00032 & {-}0.01071 & 0 & 0.00813 & 0.01916 \\
{-}0.05325 & 0.05012 & 0.00517 & 0.00013 & 0.01916 & {-}0.00813 & 0 & {-}0.04568 \\
{-}0.05012 & 0.05325 & {-}0.00013 & {-}0.00517 & {-}0.00813 & 0.01916 & {-}0.04568 & 0
\epm$}.
\ea

\section{Symmetry-enforced ZSMs of the $327$ magnetic space groups}
\label{app:table}
%
Tables~\ref{tab:zsmI}--\ref{tab:zsmIV} list the symmetry-enforced ZSMs that can host an MSS, for the $327$ MSGs whose elements contain only proper rotations, with one table per type.
These are $65$ type-I, $65$ type-II, $91$ type-III and $106$ type-IV MSGs, and we label them by their BNS numbers~\cite{Gallego2012,PerezMato2015}.
The co-irreps of each little group are obtained by decomposing its regular corepresentation~\cite{BradleyCracknell1972}.
Each row is one momentum star: the set of momenta related to $\kst$ by the elements of the MSG, modulo reciprocal lattice vectors~\cite{BradleyCracknell1972}.
We call each of these momenta an arm of the star.
The $327$ MSGs have $1{,}464$ stars of symmetry-enforced ZSMs.
Of these, $1{,}142$ stars, in $268$ MSGs, have a co-irrep that allows an NMSS or a DMSS, and these are the rows of the four tables.
By type, there are $220$, $275$, $214$ and $433$ rows, in $45$, $65$, $52$ and $106$ MSGs.
The columns are as follows.
\textit{MSG}: the BNS number, given in the first row of each group and again where a group continues on a new page.
$\kst$: one arm of the star, with its label and coordinates as printed on the Bilbao Crystallographic Server~\cite{Elcoro2021}, in units of the conventional reciprocal lattice vectors.
Where the server lists two arms of one star as separate momenta, such as $K$ and $\mathit{KA}$, we give the first.
The labels $\mathit{HA}$, $\mathit{KA}$, $\mathit{PA}$ and $\mathit{WA}$ denote $-H$, $-K$, $-P$ and $-W$; the text writes them with a prime, for example $P'$ for $\mathit{PA}$.
The server does not list $\mathit{PA}$ in the MSGs $79.27$ and $80.31$; we include it in Table~\ref{tab:zsmIII} as $-P$.
\textit{Arms}: the number of arms of the star.
$\bar{\cM}_{\kst}$: the magnetic little co-group, where a prime denotes the combination with time reversal and $1'$ is time reversal itself.
\textit{NMSS}: a check mark if a 1D co-irrep exists, so that a nondegenerate band can host an NMSS at $\kst$.
\textit{DMSS}: ``all'' if every 2D co-irrep allows a Weyl-like crossing, that is, allows $\det \vD \neq 0$ and $\det \sD \neq 0$; ``2 of 3'' if only two of the three 2D co-irreps do; ``1 of 2'' if only one of the two does; a dash if none does.
The entries ``2 of 3'' and ``1 of 2'' occur at $75$ rows, and Table~\ref{tab:chars} specifies the co-irreps by their names.
\textit{Stability criteria}: ``1'' if $\cC(L) = \cC(L_{\kst})$, the condition of the first stability criterion; ``1, 2'' if in addition $L_{\kst} \in \{T, O\}$, the condition of the second stability criterion.
A dash in the last column means that these two criteria do not apply; it does not mean that the multi-pocket SEC fails.
The first stability criterion is met at $840$ rows.
The $140$ MSGs quoted in the main text are those with a row that has a check mark in the column NMSS and ``1'' or ``1, 2'' in the column \textit{Stability criteria}: $27$ of type I, $20$ of type II, $33$ of type III and $60$ of type IV.
The momenta with cubic symmetry are the $83$ rows with ``1, 2'', which occur in $43$ MSGs.

At the $75$ rows with ``2 of 3'' or ``1 of 2'', the little co-group is $31'$, $321'$, $622$, $61'$ or $6221'$.
For each of these rows, Table~\ref{tab:chars} lists every 2D co-irrep by its name.
The names are those of the program COREPRESENTATIONS of the Bilbao Crystallographic Server~\cite{Elcoro2021,Xu2020}.
A name with two labels, such as $\bar{\Gamma}_{4}\bar{\Gamma}_{4}$ or $\bar{\Gamma}_{5}\bar{\Gamma}_{6}$, denotes one 2D co-irrep.
%

\clearpage
\refstepcounter{table}\label{tab:zsmI}
\makeatletter
{\parindent\z@\@makecaption{\fnum@table}{\textbf{Symmetry-enforced ZSMs that can host an MSS: type-I MSGs.}
One row per momentum star; see the text of Sec.~\ref{app:table} for the columns.}}
\makeatother
\begingroup\small\noindent
\begin{ruledtabular}
\begin{tabular}{llclccc}
MSG & $\kst$ & Arms & $\bar{\cM}_{\kst}$ & NMSS & DMSS & Stability criteria \\ \noalign{\vskip 1.5pt}\hline\noalign{\vskip 1.5pt}
16.1 & \makebox[2.4em][l]{$\Gamma$}$(0,\,0,\,0)$ & 1 & $222$ & -- & all & 1 \\
 & \makebox[2.4em][l]{$R$}$(1/2,\,1/2,\,1/2)$ & 1 & $222$ & -- & all & 1 \\
 & \makebox[2.4em][l]{$S$}$(1/2,\,1/2,\,0)$ & 1 & $222$ & -- & all & 1 \\
 & \makebox[2.4em][l]{$T$}$(0,\,1/2,\,1/2)$ & 1 & $222$ & -- & all & 1 \\
 & \makebox[2.4em][l]{$U$}$(1/2,\,0,\,1/2)$ & 1 & $222$ & -- & all & 1 \\
 & \makebox[2.4em][l]{$X$}$(1/2,\,0,\,0)$ & 1 & $222$ & -- & all & 1 \\
 & \makebox[2.4em][l]{$Y$}$(0,\,1/2,\,0)$ & 1 & $222$ & -- & all & 1 \\
 & \makebox[2.4em][l]{$Z$}$(0,\,0,\,1/2)$ & 1 & $222$ & -- & all & 1 \\ \noalign{\vskip 1.5pt}\hline\noalign{\vskip 1.5pt}
17.7 & \makebox[2.4em][l]{$\Gamma$}$(0,\,0,\,0)$ & 1 & $222$ & -- & all & 1 \\
 & \makebox[2.4em][l]{$R$}$(1/2,\,1/2,\,1/2)$ & 1 & $222$ & \checkmark & -- & 1 \\
 & \makebox[2.4em][l]{$S$}$(1/2,\,1/2,\,0)$ & 1 & $222$ & -- & all & 1 \\
 & \makebox[2.4em][l]{$T$}$(0,\,1/2,\,1/2)$ & 1 & $222$ & \checkmark & -- & 1 \\
 & \makebox[2.4em][l]{$U$}$(1/2,\,0,\,1/2)$ & 1 & $222$ & \checkmark & -- & 1 \\
 & \makebox[2.4em][l]{$X$}$(1/2,\,0,\,0)$ & 1 & $222$ & -- & all & 1 \\
 & \makebox[2.4em][l]{$Y$}$(0,\,1/2,\,0)$ & 1 & $222$ & -- & all & 1 \\
 & \makebox[2.4em][l]{$Z$}$(0,\,0,\,1/2)$ & 1 & $222$ & \checkmark & -- & 1 \\ \noalign{\vskip 1.5pt}\hline\noalign{\vskip 1.5pt}
18.16 & \makebox[2.4em][l]{$\Gamma$}$(0,\,0,\,0)$ & 1 & $222$ & -- & all & 1 \\
 & \makebox[2.4em][l]{$R$}$(1/2,\,1/2,\,1/2)$ & 1 & $222$ & -- & all & 1 \\
 & \makebox[2.4em][l]{$S$}$(1/2,\,1/2,\,0)$ & 1 & $222$ & -- & all & 1 \\
 & \makebox[2.4em][l]{$T$}$(0,\,1/2,\,1/2)$ & 1 & $222$ & \checkmark & -- & 1 \\
 & \makebox[2.4em][l]{$U$}$(1/2,\,0,\,1/2)$ & 1 & $222$ & \checkmark & -- & 1 \\
 & \makebox[2.4em][l]{$X$}$(1/2,\,0,\,0)$ & 1 & $222$ & \checkmark & -- & 1 \\
 & \makebox[2.4em][l]{$Y$}$(0,\,1/2,\,0)$ & 1 & $222$ & \checkmark & -- & 1 \\
 & \makebox[2.4em][l]{$Z$}$(0,\,0,\,1/2)$ & 1 & $222$ & -- & all & 1 \\ \noalign{\vskip 1.5pt}\hline\noalign{\vskip 1.5pt}
19.25 & \makebox[2.4em][l]{$\Gamma$}$(0,\,0,\,0)$ & 1 & $222$ & -- & all & 1 \\
 & \makebox[2.4em][l]{$R$}$(1/2,\,1/2,\,1/2)$ & 1 & $222$ & \checkmark & -- & 1 \\
 & \makebox[2.4em][l]{$S$}$(1/2,\,1/2,\,0)$ & 1 & $222$ & -- & all & 1 \\
 & \makebox[2.4em][l]{$T$}$(0,\,1/2,\,1/2)$ & 1 & $222$ & -- & all & 1 \\
 & \makebox[2.4em][l]{$U$}$(1/2,\,0,\,1/2)$ & 1 & $222$ & -- & all & 1 \\
 & \makebox[2.4em][l]{$X$}$(1/2,\,0,\,0)$ & 1 & $222$ & \checkmark & -- & 1 \\
 & \makebox[2.4em][l]{$Y$}$(0,\,1/2,\,0)$ & 1 & $222$ & \checkmark & -- & 1 \\
 & \makebox[2.4em][l]{$Z$}$(0,\,0,\,1/2)$ & 1 & $222$ & \checkmark & -- & 1 \\ \noalign{\vskip 1.5pt}\hline\noalign{\vskip 1.5pt}
20.31 & \makebox[2.4em][l]{$\Gamma$}$(0,\,0,\,0)$ & 1 & $222$ & -- & all & 1 \\
 & \makebox[2.4em][l]{$T$}$(1,\,0,\,1/2)$ & 1 & $222$ & \checkmark & -- & 1 \\
 & \makebox[2.4em][l]{$Y$}$(1,\,0,\,0)$ & 1 & $222$ & -- & all & 1 \\
 & \makebox[2.4em][l]{$Z$}$(0,\,0,\,1/2)$ & 1 & $222$ & \checkmark & -- & 1 \\ \noalign{\vskip 1.5pt}\hline\noalign{\vskip 1.5pt}
21.38 & \makebox[2.4em][l]{$\Gamma$}$(0,\,0,\,0)$ & 1 & $222$ & -- & all & 1 \\
 & \makebox[2.4em][l]{$T$}$(1,\,0,\,1/2)$ & 1 & $222$ & -- & all & 1 \\
 & \makebox[2.4em][l]{$Y$}$(1,\,0,\,0)$ & 1 & $222$ & -- & all & 1 \\
 & \makebox[2.4em][l]{$Z$}$(0,\,0,\,1/2)$ & 1 & $222$ & -- & all & 1 \\ \noalign{\vskip 1.5pt}\hline\noalign{\vskip 1.5pt}
22.45 & \makebox[2.4em][l]{$\Gamma$}$(0,\,0,\,0)$ & 1 & $222$ & -- & all & 1 \\
 & \makebox[2.4em][l]{$T$}$(1,\,0,\,0)$ & 1 & $222$ & -- & all & 1 \\
 & \makebox[2.4em][l]{$Y$}$(0,\,1,\,0)$ & 1 & $222$ & -- & all & 1 \\
 & \makebox[2.4em][l]{$Z$}$(0,\,0,\,1)$ & 1 & $222$ & -- & all & 1 \\ \noalign{\vskip 1.5pt}\hline\noalign{\vskip 1.5pt}
23.49 & \makebox[2.4em][l]{$\Gamma$}$(0,\,0,\,0)$ & 1 & $222$ & -- & all & 1 \\
 & \makebox[2.4em][l]{$W$}$(1/2,\,1/2,\,1/2)$ & 1 & $222$ & -- & all & 1 \\
 & \makebox[2.4em][l]{$\mathit{WA}$}$(-1/2,\,-1/2,\,-1/2)$ & 1 & $222$ & -- & all & 1 \\
 & \makebox[2.4em][l]{$X$}$(1,\,1,\,1)$ & 1 & $222$ & -- & all & 1 \\ \noalign{\vskip 1.5pt}\hline\noalign{\vskip 1.5pt}
24.53 & \makebox[2.4em][l]{$\Gamma$}$(0,\,0,\,0)$ & 1 & $222$ & -- & all & 1 \\
 & \makebox[2.4em][l]{$W$}$(1/2,\,1/2,\,1/2)$ & 1 & $222$ & \checkmark & -- & 1 \\
 & \makebox[2.4em][l]{$\mathit{WA}$}$(-1/2,\,-1/2,\,-1/2)$ & 1 & $222$ & \checkmark & -- & 1 \\
 & \makebox[2.4em][l]{$X$}$(1,\,1,\,1)$ & 1 & $222$ & -- & all & 1 \\ \noalign{\vskip 1.5pt}\hline\noalign{\vskip 1.5pt}
89.87 & \makebox[2.4em][l]{$\Gamma$}$(0,\,0,\,0)$ & 1 & $422$ & -- & all & 1 \\
 & \makebox[2.4em][l]{$A$}$(1/2,\,1/2,\,1/2)$ & 1 & $422$ & -- & all & 1 \\
 & \makebox[2.4em][l]{$M$}$(1/2,\,1/2,\,0)$ & 1 & $422$ & -- & all & 1 \\
\end{tabular}
\end{ruledtabular}\par
\endgroup
\clearpage
\makeatletter
{\parindent\z@\@makecaption{\fnum@table}{(Continued.)}}
\makeatother
\begingroup\small\noindent
\begin{ruledtabular}
\begin{tabular}{llclccc}
MSG & $\kst$ & Arms & $\bar{\cM}_{\kst}$ & NMSS & DMSS & Stability criteria \\ \noalign{\vskip 1.5pt}\hline\noalign{\vskip 1.5pt}
89.87 & \makebox[2.4em][l]{$R$}$(0,\,1/2,\,1/2)$ & 2 & $222$ & -- & all & -- \\
 & \makebox[2.4em][l]{$X$}$(0,\,1/2,\,0)$ & 2 & $222$ & -- & all & -- \\
 & \makebox[2.4em][l]{$Z$}$(0,\,0,\,1/2)$ & 1 & $422$ & -- & all & 1 \\ \noalign{\vskip 1.5pt}\hline\noalign{\vskip 1.5pt}
90.95 & \makebox[2.4em][l]{$\Gamma$}$(0,\,0,\,0)$ & 1 & $422$ & -- & all & 1 \\
 & \makebox[2.4em][l]{$A$}$(1/2,\,1/2,\,1/2)$ & 1 & $422$ & -- & all & 1 \\
 & \makebox[2.4em][l]{$M$}$(1/2,\,1/2,\,0)$ & 1 & $422$ & -- & all & 1 \\
 & \makebox[2.4em][l]{$R$}$(0,\,1/2,\,1/2)$ & 2 & $222$ & \checkmark & -- & -- \\
 & \makebox[2.4em][l]{$X$}$(0,\,1/2,\,0)$ & 2 & $222$ & \checkmark & -- & -- \\
 & \makebox[2.4em][l]{$Z$}$(0,\,0,\,1/2)$ & 1 & $422$ & -- & all & 1 \\ \noalign{\vskip 1.5pt}\hline\noalign{\vskip 1.5pt}
91.103 & \makebox[2.4em][l]{$\Gamma$}$(0,\,0,\,0)$ & 1 & $422$ & -- & all & 1 \\
 & \makebox[2.4em][l]{$A$}$(1/2,\,1/2,\,1/2)$ & 1 & $422$ & \checkmark & -- & 1 \\
 & \makebox[2.4em][l]{$M$}$(1/2,\,1/2,\,0)$ & 1 & $422$ & -- & all & 1 \\
 & \makebox[2.4em][l]{$R$}$(0,\,1/2,\,1/2)$ & 2 & $222$ & \checkmark & -- & -- \\
 & \makebox[2.4em][l]{$X$}$(0,\,1/2,\,0)$ & 2 & $222$ & -- & all & -- \\
 & \makebox[2.4em][l]{$Z$}$(0,\,0,\,1/2)$ & 1 & $422$ & \checkmark & -- & 1 \\ \noalign{\vskip 1.5pt}\hline\noalign{\vskip 1.5pt}
92.111 & \makebox[2.4em][l]{$\Gamma$}$(0,\,0,\,0)$ & 1 & $422$ & -- & all & 1 \\
 & \makebox[2.4em][l]{$A$}$(1/2,\,1/2,\,1/2)$ & 1 & $422$ & \checkmark & -- & 1 \\
 & \makebox[2.4em][l]{$M$}$(1/2,\,1/2,\,0)$ & 1 & $422$ & -- & all & 1 \\
 & \makebox[2.4em][l]{$R$}$(0,\,1/2,\,1/2)$ & 2 & $222$ & -- & all & -- \\
 & \makebox[2.4em][l]{$X$}$(0,\,1/2,\,0)$ & 2 & $222$ & \checkmark & -- & -- \\
 & \makebox[2.4em][l]{$Z$}$(0,\,0,\,1/2)$ & 1 & $422$ & \checkmark & -- & 1 \\ \noalign{\vskip 1.5pt}\hline\noalign{\vskip 1.5pt}
93.119 & \makebox[2.4em][l]{$\Gamma$}$(0,\,0,\,0)$ & 1 & $422$ & -- & all & 1 \\
 & \makebox[2.4em][l]{$A$}$(1/2,\,1/2,\,1/2)$ & 1 & $422$ & -- & all & 1 \\
 & \makebox[2.4em][l]{$M$}$(1/2,\,1/2,\,0)$ & 1 & $422$ & -- & all & 1 \\
 & \makebox[2.4em][l]{$R$}$(0,\,1/2,\,1/2)$ & 2 & $222$ & -- & all & -- \\
 & \makebox[2.4em][l]{$X$}$(0,\,1/2,\,0)$ & 2 & $222$ & -- & all & -- \\
 & \makebox[2.4em][l]{$Z$}$(0,\,0,\,1/2)$ & 1 & $422$ & -- & all & 1 \\ \noalign{\vskip 1.5pt}\hline\noalign{\vskip 1.5pt}
94.127 & \makebox[2.4em][l]{$\Gamma$}$(0,\,0,\,0)$ & 1 & $422$ & -- & all & 1 \\
 & \makebox[2.4em][l]{$A$}$(1/2,\,1/2,\,1/2)$ & 1 & $422$ & -- & all & 1 \\
 & \makebox[2.4em][l]{$M$}$(1/2,\,1/2,\,0)$ & 1 & $422$ & -- & all & 1 \\
 & \makebox[2.4em][l]{$R$}$(0,\,1/2,\,1/2)$ & 2 & $222$ & \checkmark & -- & -- \\
 & \makebox[2.4em][l]{$X$}$(0,\,1/2,\,0)$ & 2 & $222$ & \checkmark & -- & -- \\
 & \makebox[2.4em][l]{$Z$}$(0,\,0,\,1/2)$ & 1 & $422$ & -- & all & 1 \\ \noalign{\vskip 1.5pt}\hline\noalign{\vskip 1.5pt}
95.135 & \makebox[2.4em][l]{$\Gamma$}$(0,\,0,\,0)$ & 1 & $422$ & -- & all & 1 \\
 & \makebox[2.4em][l]{$A$}$(1/2,\,1/2,\,1/2)$ & 1 & $422$ & \checkmark & -- & 1 \\
 & \makebox[2.4em][l]{$M$}$(1/2,\,1/2,\,0)$ & 1 & $422$ & -- & all & 1 \\
 & \makebox[2.4em][l]{$R$}$(0,\,1/2,\,1/2)$ & 2 & $222$ & \checkmark & -- & -- \\
 & \makebox[2.4em][l]{$X$}$(0,\,1/2,\,0)$ & 2 & $222$ & -- & all & -- \\
 & \makebox[2.4em][l]{$Z$}$(0,\,0,\,1/2)$ & 1 & $422$ & \checkmark & -- & 1 \\ \noalign{\vskip 1.5pt}\hline\noalign{\vskip 1.5pt}
96.143 & \makebox[2.4em][l]{$\Gamma$}$(0,\,0,\,0)$ & 1 & $422$ & -- & all & 1 \\
 & \makebox[2.4em][l]{$A$}$(1/2,\,1/2,\,1/2)$ & 1 & $422$ & \checkmark & -- & 1 \\
 & \makebox[2.4em][l]{$M$}$(1/2,\,1/2,\,0)$ & 1 & $422$ & -- & all & 1 \\
 & \makebox[2.4em][l]{$R$}$(0,\,1/2,\,1/2)$ & 2 & $222$ & -- & all & -- \\
 & \makebox[2.4em][l]{$X$}$(0,\,1/2,\,0)$ & 2 & $222$ & \checkmark & -- & -- \\
 & \makebox[2.4em][l]{$Z$}$(0,\,0,\,1/2)$ & 1 & $422$ & \checkmark & -- & 1 \\ \noalign{\vskip 1.5pt}\hline\noalign{\vskip 1.5pt}
97.151 & \makebox[2.4em][l]{$\Gamma$}$(0,\,0,\,0)$ & 1 & $422$ & -- & all & 1 \\
 & \makebox[2.4em][l]{$M$}$(1,\,1,\,1)$ & 1 & $422$ & -- & all & 1 \\
 & \makebox[2.4em][l]{$P$}$(1/2,\,1/2,\,1/2)$ & 2 & $222$ & -- & all & -- \\
 & \makebox[2.4em][l]{$X$}$(1/2,\,1/2,\,0)$ & 2 & $222$ & -- & all & -- \\ \noalign{\vskip 1.5pt}\hline\noalign{\vskip 1.5pt}
98.157 & \makebox[2.4em][l]{$\Gamma$}$(0,\,0,\,0)$ & 1 & $422$ & -- & all & 1 \\
 & \makebox[2.4em][l]{$M$}$(1,\,1,\,1)$ & 1 & $422$ & -- & all & 1 \\
 & \makebox[2.4em][l]{$P$}$(1/2,\,1/2,\,1/2)$ & 2 & $222$ & \checkmark & -- & -- \\
 & \makebox[2.4em][l]{$X$}$(1/2,\,1/2,\,0)$ & 2 & $222$ & -- & all & -- \\ \noalign{\vskip 1.5pt}\hline\noalign{\vskip 1.5pt}
149.21 & \makebox[2.4em][l]{$\Gamma$}$(0,\,0,\,0)$ & 1 & $32$ & \checkmark & all & 1 \\
 & \makebox[2.4em][l]{$A$}$(0,\,0,\,1/2)$ & 1 & $32$ & \checkmark & all & 1 \\
\end{tabular}
\end{ruledtabular}\par
\endgroup
\clearpage
\makeatletter
{\parindent\z@\@makecaption{\fnum@table}{(Continued.)}}
\makeatother
\begingroup\small\noindent
\begin{ruledtabular}
\begin{tabular}{llclccc}
MSG & $\kst$ & Arms & $\bar{\cM}_{\kst}$ & NMSS & DMSS & Stability criteria \\ \noalign{\vskip 1.5pt}\hline\noalign{\vskip 1.5pt}
150.25 & \makebox[2.4em][l]{$\Gamma$}$(0,\,0,\,0)$ & 1 & $32$ & \checkmark & all & 1 \\
 & \makebox[2.4em][l]{$A$}$(0,\,0,\,1/2)$ & 1 & $32$ & \checkmark & all & 1 \\
 & \makebox[2.4em][l]{$H$}$(1/3,\,1/3,\,1/2)$ & 1 & $32$ & \checkmark & all & 1 \\
 & \makebox[2.4em][l]{$\mathit{HA}$}$(-1/3,\,-1/3,\,-1/2)$ & 1 & $32$ & \checkmark & all & 1 \\
 & \makebox[2.4em][l]{$K$}$(1/3,\,1/3,\,0)$ & 1 & $32$ & \checkmark & all & 1 \\
 & \makebox[2.4em][l]{$\mathit{KA}$}$(-1/3,\,-1/3,\,0)$ & 1 & $32$ & \checkmark & all & 1 \\ \noalign{\vskip 1.5pt}\hline\noalign{\vskip 1.5pt}
151.29 & \makebox[2.4em][l]{$\Gamma$}$(0,\,0,\,0)$ & 1 & $32$ & \checkmark & all & 1 \\
 & \makebox[2.4em][l]{$A$}$(0,\,0,\,1/2)$ & 1 & $32$ & \checkmark & all & 1 \\ \noalign{\vskip 1.5pt}\hline\noalign{\vskip 1.5pt}
152.33 & \makebox[2.4em][l]{$\Gamma$}$(0,\,0,\,0)$ & 1 & $32$ & \checkmark & all & 1 \\
 & \makebox[2.4em][l]{$A$}$(0,\,0,\,1/2)$ & 1 & $32$ & \checkmark & all & 1 \\
 & \makebox[2.4em][l]{$H$}$(1/3,\,1/3,\,1/2)$ & 1 & $32$ & \checkmark & all & 1 \\
 & \makebox[2.4em][l]{$\mathit{HA}$}$(-1/3,\,-1/3,\,-1/2)$ & 1 & $32$ & \checkmark & all & 1 \\
 & \makebox[2.4em][l]{$K$}$(1/3,\,1/3,\,0)$ & 1 & $32$ & \checkmark & all & 1 \\
 & \makebox[2.4em][l]{$\mathit{KA}$}$(-1/3,\,-1/3,\,0)$ & 1 & $32$ & \checkmark & all & 1 \\ \noalign{\vskip 1.5pt}\hline\noalign{\vskip 1.5pt}
153.37 & \makebox[2.4em][l]{$\Gamma$}$(0,\,0,\,0)$ & 1 & $32$ & \checkmark & all & 1 \\
 & \makebox[2.4em][l]{$A$}$(0,\,0,\,1/2)$ & 1 & $32$ & \checkmark & all & 1 \\ \noalign{\vskip 1.5pt}\hline\noalign{\vskip 1.5pt}
154.41 & \makebox[2.4em][l]{$\Gamma$}$(0,\,0,\,0)$ & 1 & $32$ & \checkmark & all & 1 \\
 & \makebox[2.4em][l]{$A$}$(0,\,0,\,1/2)$ & 1 & $32$ & \checkmark & all & 1 \\
 & \makebox[2.4em][l]{$H$}$(1/3,\,1/3,\,1/2)$ & 1 & $32$ & \checkmark & all & 1 \\
 & \makebox[2.4em][l]{$\mathit{HA}$}$(-1/3,\,-1/3,\,-1/2)$ & 1 & $32$ & \checkmark & all & 1 \\
 & \makebox[2.4em][l]{$K$}$(1/3,\,1/3,\,0)$ & 1 & $32$ & \checkmark & all & 1 \\
 & \makebox[2.4em][l]{$\mathit{KA}$}$(-1/3,\,-1/3,\,0)$ & 1 & $32$ & \checkmark & all & 1 \\ \noalign{\vskip 1.5pt}\hline\noalign{\vskip 1.5pt}
155.45 & \makebox[2.4em][l]{$\Gamma$}$(0,\,0,\,0)$ & 1 & $32$ & \checkmark & all & 1 \\
 & \makebox[2.4em][l]{$T$}$(0,\,0,\,3/2)$ & 1 & $32$ & \checkmark & all & 1 \\ \noalign{\vskip 1.5pt}\hline\noalign{\vskip 1.5pt}
177.149 & \makebox[2.4em][l]{$\Gamma$}$(0,\,0,\,0)$ & 1 & $622$ & -- & 2 of 3 & 1 \\
 & \makebox[2.4em][l]{$A$}$(0,\,0,\,1/2)$ & 1 & $622$ & -- & 2 of 3 & 1 \\
 & \makebox[2.4em][l]{$H$}$(1/3,\,1/3,\,1/2)$ & 2 & $32$ & \checkmark & all & 1 \\
 & \makebox[2.4em][l]{$K$}$(1/3,\,1/3,\,0)$ & 2 & $32$ & \checkmark & all & 1 \\
 & \makebox[2.4em][l]{$L$}$(1/2,\,0,\,1/2)$ & 3 & $222$ & -- & all & -- \\
 & \makebox[2.4em][l]{$M$}$(1/2,\,0,\,0)$ & 3 & $222$ & -- & all & -- \\ \noalign{\vskip 1.5pt}\hline\noalign{\vskip 1.5pt}
178.155 & \makebox[2.4em][l]{$\Gamma$}$(0,\,0,\,0)$ & 1 & $622$ & -- & 2 of 3 & 1 \\
 & \makebox[2.4em][l]{$A$}$(0,\,0,\,1/2)$ & 1 & $622$ & \checkmark & -- & 1 \\
 & \makebox[2.4em][l]{$H$}$(1/3,\,1/3,\,1/2)$ & 2 & $32$ & \checkmark & all & 1 \\
 & \makebox[2.4em][l]{$K$}$(1/3,\,1/3,\,0)$ & 2 & $32$ & \checkmark & all & 1 \\
 & \makebox[2.4em][l]{$L$}$(1/2,\,0,\,1/2)$ & 3 & $222$ & \checkmark & -- & -- \\
 & \makebox[2.4em][l]{$M$}$(1/2,\,0,\,0)$ & 3 & $222$ & -- & all & -- \\ \noalign{\vskip 1.5pt}\hline\noalign{\vskip 1.5pt}
179.161 & \makebox[2.4em][l]{$\Gamma$}$(0,\,0,\,0)$ & 1 & $622$ & -- & 2 of 3 & 1 \\
 & \makebox[2.4em][l]{$A$}$(0,\,0,\,1/2)$ & 1 & $622$ & \checkmark & -- & 1 \\
 & \makebox[2.4em][l]{$H$}$(1/3,\,1/3,\,1/2)$ & 2 & $32$ & \checkmark & all & 1 \\
 & \makebox[2.4em][l]{$K$}$(1/3,\,1/3,\,0)$ & 2 & $32$ & \checkmark & all & 1 \\
 & \makebox[2.4em][l]{$L$}$(1/2,\,0,\,1/2)$ & 3 & $222$ & \checkmark & -- & -- \\
 & \makebox[2.4em][l]{$M$}$(1/2,\,0,\,0)$ & 3 & $222$ & -- & all & -- \\ \noalign{\vskip 1.5pt}\hline\noalign{\vskip 1.5pt}
180.167 & \makebox[2.4em][l]{$\Gamma$}$(0,\,0,\,0)$ & 1 & $622$ & -- & 2 of 3 & 1 \\
 & \makebox[2.4em][l]{$A$}$(0,\,0,\,1/2)$ & 1 & $622$ & -- & 2 of 3 & 1 \\
 & \makebox[2.4em][l]{$H$}$(1/3,\,1/3,\,1/2)$ & 2 & $32$ & \checkmark & all & 1 \\
 & \makebox[2.4em][l]{$K$}$(1/3,\,1/3,\,0)$ & 2 & $32$ & \checkmark & all & 1 \\
 & \makebox[2.4em][l]{$L$}$(1/2,\,0,\,1/2)$ & 3 & $222$ & -- & all & -- \\
 & \makebox[2.4em][l]{$M$}$(1/2,\,0,\,0)$ & 3 & $222$ & -- & all & -- \\ \noalign{\vskip 1.5pt}\hline\noalign{\vskip 1.5pt}
181.173 & \makebox[2.4em][l]{$\Gamma$}$(0,\,0,\,0)$ & 1 & $622$ & -- & 2 of 3 & 1 \\
 & \makebox[2.4em][l]{$A$}$(0,\,0,\,1/2)$ & 1 & $622$ & -- & 2 of 3 & 1 \\
 & \makebox[2.4em][l]{$H$}$(1/3,\,1/3,\,1/2)$ & 2 & $32$ & \checkmark & all & 1 \\
 & \makebox[2.4em][l]{$K$}$(1/3,\,1/3,\,0)$ & 2 & $32$ & \checkmark & all & 1 \\
 & \makebox[2.4em][l]{$L$}$(1/2,\,0,\,1/2)$ & 3 & $222$ & -- & all & -- \\
 & \makebox[2.4em][l]{$M$}$(1/2,\,0,\,0)$ & 3 & $222$ & -- & all & -- \\ \noalign{\vskip 1.5pt}\hline\noalign{\vskip 1.5pt}
182.179 & \makebox[2.4em][l]{$\Gamma$}$(0,\,0,\,0)$ & 1 & $622$ & -- & 2 of 3 & 1 \\
\end{tabular}
\end{ruledtabular}\par
\endgroup
\clearpage
\makeatletter
{\parindent\z@\@makecaption{\fnum@table}{(Continued.)}}
\makeatother
\begingroup\small\noindent
\begin{ruledtabular}
\begin{tabular}{llclccc}
MSG & $\kst$ & Arms & $\bar{\cM}_{\kst}$ & NMSS & DMSS & Stability criteria \\ \noalign{\vskip 1.5pt}\hline\noalign{\vskip 1.5pt}
182.179 & \makebox[2.4em][l]{$A$}$(0,\,0,\,1/2)$ & 1 & $622$ & \checkmark & -- & 1 \\
 & \makebox[2.4em][l]{$H$}$(1/3,\,1/3,\,1/2)$ & 2 & $32$ & \checkmark & all & 1 \\
 & \makebox[2.4em][l]{$K$}$(1/3,\,1/3,\,0)$ & 2 & $32$ & \checkmark & all & 1 \\
 & \makebox[2.4em][l]{$L$}$(1/2,\,0,\,1/2)$ & 3 & $222$ & \checkmark & -- & -- \\
 & \makebox[2.4em][l]{$M$}$(1/2,\,0,\,0)$ & 3 & $222$ & -- & all & -- \\ \noalign{\vskip 1.5pt}\hline\noalign{\vskip 1.5pt}
195.1 & \makebox[2.4em][l]{$\Gamma$}$(0,\,0,\,0)$ & 1 & $23$ & -- & all & 1, 2 \\
 & \makebox[2.4em][l]{$M$}$(1/2,\,1/2,\,0)$ & 3 & $222$ & -- & all & -- \\
 & \makebox[2.4em][l]{$R$}$(1/2,\,1/2,\,1/2)$ & 1 & $23$ & -- & all & 1, 2 \\
 & \makebox[2.4em][l]{$X$}$(0,\,1/2,\,0)$ & 3 & $222$ & -- & all & -- \\ \noalign{\vskip 1.5pt}\hline\noalign{\vskip 1.5pt}
196.4 & \makebox[2.4em][l]{$\Gamma$}$(0,\,0,\,0)$ & 1 & $23$ & -- & all & 1, 2 \\
 & \makebox[2.4em][l]{$X$}$(0,\,1,\,0)$ & 3 & $222$ & -- & all & -- \\ \noalign{\vskip 1.5pt}\hline\noalign{\vskip 1.5pt}
197.7 & \makebox[2.4em][l]{$\Gamma$}$(0,\,0,\,0)$ & 1 & $23$ & -- & all & 1, 2 \\
 & \makebox[2.4em][l]{$H$}$(1,\,1,\,1)$ & 1 & $23$ & -- & all & 1, 2 \\
 & \makebox[2.4em][l]{$P$}$(1/2,\,1/2,\,1/2)$ & 1 & $23$ & -- & all & 1, 2 \\
 & \makebox[2.4em][l]{$\mathit{PA}$}$(-1/2,\,-1/2,\,-1/2)$ & 1 & $23$ & -- & all & 1, 2 \\ \noalign{\vskip 1.5pt}\hline\noalign{\vskip 1.5pt}
198.9 & \makebox[2.4em][l]{$\Gamma$}$(0,\,0,\,0)$ & 1 & $23$ & -- & all & 1, 2 \\
 & \makebox[2.4em][l]{$M$}$(1/2,\,1/2,\,0)$ & 3 & $222$ & -- & all & -- \\
 & \makebox[2.4em][l]{$R$}$(1/2,\,1/2,\,1/2)$ & 1 & $23$ & \checkmark & -- & 1, 2 \\
 & \makebox[2.4em][l]{$X$}$(0,\,1/2,\,0)$ & 3 & $222$ & \checkmark & -- & -- \\ \noalign{\vskip 1.5pt}\hline\noalign{\vskip 1.5pt}
199.12 & \makebox[2.4em][l]{$\Gamma$}$(0,\,0,\,0)$ & 1 & $23$ & -- & all & 1, 2 \\
 & \makebox[2.4em][l]{$H$}$(1,\,1,\,1)$ & 1 & $23$ & -- & all & 1, 2 \\
 & \makebox[2.4em][l]{$P$}$(1/2,\,1/2,\,1/2)$ & 1 & $23$ & \checkmark & -- & 1, 2 \\
 & \makebox[2.4em][l]{$\mathit{PA}$}$(-1/2,\,-1/2,\,-1/2)$ & 1 & $23$ & \checkmark & -- & 1, 2 \\ \noalign{\vskip 1.5pt}\hline\noalign{\vskip 1.5pt}
207.40 & \makebox[2.4em][l]{$\Gamma$}$(0,\,0,\,0)$ & 1 & $432$ & -- & all & 1, 2 \\
 & \makebox[2.4em][l]{$M$}$(1/2,\,1/2,\,0)$ & 3 & $422$ & -- & all & -- \\
 & \makebox[2.4em][l]{$R$}$(1/2,\,1/2,\,1/2)$ & 1 & $432$ & -- & all & 1, 2 \\
 & \makebox[2.4em][l]{$X$}$(0,\,1/2,\,0)$ & 3 & $422$ & -- & all & -- \\ \noalign{\vskip 1.5pt}\hline\noalign{\vskip 1.5pt}
208.44 & \makebox[2.4em][l]{$\Gamma$}$(0,\,0,\,0)$ & 1 & $432$ & -- & all & 1, 2 \\
 & \makebox[2.4em][l]{$M$}$(1/2,\,1/2,\,0)$ & 3 & $422$ & -- & all & -- \\
 & \makebox[2.4em][l]{$R$}$(1/2,\,1/2,\,1/2)$ & 1 & $432$ & -- & all & 1, 2 \\
 & \makebox[2.4em][l]{$X$}$(0,\,1/2,\,0)$ & 3 & $422$ & -- & all & -- \\ \noalign{\vskip 1.5pt}\hline\noalign{\vskip 1.5pt}
209.48 & \makebox[2.4em][l]{$\Gamma$}$(0,\,0,\,0)$ & 1 & $432$ & -- & all & 1, 2 \\
 & \makebox[2.4em][l]{$L$}$(1/2,\,1/2,\,1/2)$ & 4 & $32$ & \checkmark & all & -- \\
 & \makebox[2.4em][l]{$W$}$(1/2,\,1,\,0)$ & 6 & $222$ & -- & all & -- \\
 & \makebox[2.4em][l]{$X$}$(0,\,1,\,0)$ & 3 & $422$ & -- & all & -- \\ \noalign{\vskip 1.5pt}\hline\noalign{\vskip 1.5pt}
210.52 & \makebox[2.4em][l]{$\Gamma$}$(0,\,0,\,0)$ & 1 & $432$ & -- & all & 1, 2 \\
 & \makebox[2.4em][l]{$L$}$(1/2,\,1/2,\,1/2)$ & 4 & $32$ & \checkmark & all & -- \\
 & \makebox[2.4em][l]{$W$}$(1/2,\,1,\,0)$ & 6 & $222$ & \checkmark & -- & -- \\
 & \makebox[2.4em][l]{$X$}$(0,\,1,\,0)$ & 3 & $422$ & -- & all & -- \\ \noalign{\vskip 1.5pt}\hline\noalign{\vskip 1.5pt}
211.56 & \makebox[2.4em][l]{$\Gamma$}$(0,\,0,\,0)$ & 1 & $432$ & -- & all & 1, 2 \\
 & \makebox[2.4em][l]{$H$}$(1,\,1,\,1)$ & 1 & $432$ & -- & all & 1, 2 \\
 & \makebox[2.4em][l]{$N$}$(1/2,\,1/2,\,0)$ & 6 & $222$ & -- & all & -- \\
 & \makebox[2.4em][l]{$P$}$(1/2,\,1/2,\,1/2)$ & 2 & $23$ & -- & all & 1, 2 \\ \noalign{\vskip 1.5pt}\hline\noalign{\vskip 1.5pt}
212.59 & \makebox[2.4em][l]{$\Gamma$}$(0,\,0,\,0)$ & 1 & $432$ & -- & all & 1, 2 \\
 & \makebox[2.4em][l]{$M$}$(1/2,\,1/2,\,0)$ & 3 & $422$ & -- & all & -- \\
 & \makebox[2.4em][l]{$R$}$(1/2,\,1/2,\,1/2)$ & 1 & $432$ & \checkmark & -- & 1, 2 \\
 & \makebox[2.4em][l]{$X$}$(0,\,1/2,\,0)$ & 3 & $422$ & \checkmark & -- & -- \\ \noalign{\vskip 1.5pt}\hline\noalign{\vskip 1.5pt}
213.63 & \makebox[2.4em][l]{$\Gamma$}$(0,\,0,\,0)$ & 1 & $432$ & -- & all & 1, 2 \\
 & \makebox[2.4em][l]{$M$}$(1/2,\,1/2,\,0)$ & 3 & $422$ & -- & all & -- \\
 & \makebox[2.4em][l]{$R$}$(1/2,\,1/2,\,1/2)$ & 1 & $432$ & \checkmark & -- & 1, 2 \\
 & \makebox[2.4em][l]{$X$}$(0,\,1/2,\,0)$ & 3 & $422$ & \checkmark & -- & -- \\ \noalign{\vskip 1.5pt}\hline\noalign{\vskip 1.5pt}
214.67 & \makebox[2.4em][l]{$\Gamma$}$(0,\,0,\,0)$ & 1 & $432$ & -- & all & 1, 2 \\
 & \makebox[2.4em][l]{$H$}$(1,\,1,\,1)$ & 1 & $432$ & -- & all & 1, 2 \\
 & \makebox[2.4em][l]{$N$}$(1/2,\,1/2,\,0)$ & 6 & $222$ & -- & all & -- \\
 & \makebox[2.4em][l]{$P$}$(1/2,\,1/2,\,1/2)$ & 2 & $23$ & \checkmark & -- & 1, 2 \\
\end{tabular}
\end{ruledtabular}\par
\endgroup


\clearpage
\refstepcounter{table}\label{tab:zsmII}
\makeatletter
{\parindent\z@\@makecaption{\fnum@table}{\textbf{Symmetry-enforced ZSMs that can host an MSS: type-II MSGs.}
Columns as in Table~\ref{tab:zsmI}.}}
\makeatother
\begingroup\small\noindent
\begin{ruledtabular}
\begin{tabular}{llclccc}
MSG & $\kst$ & Arms & $\bar{\cM}_{\kst}$ & NMSS & DMSS & Stability criteria \\ \noalign{\vskip 1.5pt}\hline\noalign{\vskip 1.5pt}
1.2 & \makebox[2.4em][l]{$\Gamma$}$(0,\,0,\,0)$ & 1 & $11'$ & -- & all & 1 \\
 & \makebox[2.4em][l]{$R$}$(1/2,\,1/2,\,1/2)$ & 1 & $11'$ & -- & all & 1 \\
 & \makebox[2.4em][l]{$T$}$(0,\,1/2,\,1/2)$ & 1 & $11'$ & -- & all & 1 \\
 & \makebox[2.4em][l]{$U$}$(1/2,\,0,\,1/2)$ & 1 & $11'$ & -- & all & 1 \\
 & \makebox[2.4em][l]{$V$}$(1/2,\,1/2,\,0)$ & 1 & $11'$ & -- & all & 1 \\
 & \makebox[2.4em][l]{$X$}$(1/2,\,0,\,0)$ & 1 & $11'$ & -- & all & 1 \\
 & \makebox[2.4em][l]{$Y$}$(0,\,1/2,\,0)$ & 1 & $11'$ & -- & all & 1 \\
\end{tabular}
\end{ruledtabular}\par
\endgroup
\clearpage
\makeatletter
{\parindent\z@\@makecaption{\fnum@table}{(Continued.)}}
\makeatother
\begingroup\small\noindent
\begin{ruledtabular}
\begin{tabular}{llclccc}
MSG & $\kst$ & Arms & $\bar{\cM}_{\kst}$ & NMSS & DMSS & Stability criteria \\ \noalign{\vskip 1.5pt}\hline\noalign{\vskip 1.5pt}
21.39 & \makebox[2.4em][l]{$T$}$(1,\,0,\,1/2)$ & 1 & $2221'$ & -- & all & 1 \\
 & \makebox[2.4em][l]{$Y$}$(1,\,0,\,0)$ & 1 & $2221'$ & -- & all & 1 \\
 & \makebox[2.4em][l]{$Z$}$(0,\,0,\,1/2)$ & 1 & $2221'$ & -- & all & 1 \\ \noalign{\vskip 1.5pt}\hline\noalign{\vskip 1.5pt}
22.46 & \makebox[2.4em][l]{$\Gamma$}$(0,\,0,\,0)$ & 1 & $2221'$ & -- & all & 1 \\
 & \makebox[2.4em][l]{$L$}$(1/2,\,1/2,\,1/2)$ & 4 & $11'$ & -- & all & -- \\
 & \makebox[2.4em][l]{$T$}$(1,\,0,\,0)$ & 1 & $2221'$ & -- & all & 1 \\
 & \makebox[2.4em][l]{$Y$}$(0,\,1,\,0)$ & 1 & $2221'$ & -- & all & 1 \\
\end{tabular}
\end{ruledtabular}\par
\endgroup
\clearpage
\makeatletter
{\parindent\z@\@makecaption{\fnum@table}{(Continued.)}}
\makeatother
\begingroup\small\noindent
\begin{ruledtabular}
\begin{tabular}{llclccc}
MSG & $\kst$ & Arms & $\bar{\cM}_{\kst}$ & NMSS & DMSS & Stability criteria \\ \noalign{\vskip 1.5pt}\hline\noalign{\vskip 1.5pt}
80.30 & \makebox[2.4em][l]{$X$}$(1/2,\,1/2,\,0)$ & 2 & $21'$ & -- & all & -- \\ \noalign{\vskip 1.5pt}\hline\noalign{\vskip 1.5pt}
89.88 & \makebox[2.4em][l]{$\Gamma$}$(0,\,0,\,0)$ & 1 & $4221'$ & -- & all & 1 \\
 & \makebox[2.4em][l]{$A$}$(1/2,\,1/2,\,1/2)$ & 1 & $4221'$ & -- & all & 1 \\
 & \makebox[2.4em][l]{$M$}$(1/2,\,1/2,\,0)$ & 1 & $4221'$ & -- & all & 1 \\
 & \makebox[2.4em][l]{$R$}$(0,\,1/2,\,1/2)$ & 2 & $2221'$ & -- & all & -- \\
 & \makebox[2.4em][l]{$X$}$(0,\,1/2,\,0)$ & 2 & $2221'$ & -- & all & -- \\
 & \makebox[2.4em][l]{$Z$}$(0,\,0,\,1/2)$ & 1 & $4221'$ & -- & all & 1 \\
\end{tabular}
\end{ruledtabular}\par
\endgroup
\clearpage
\makeatletter
{\parindent\z@\@makecaption{\fnum@table}{(Continued.)}}
\makeatother
\begingroup\small\noindent
\begin{ruledtabular}
\begin{tabular}{llclccc}
MSG & $\kst$ & Arms & $\bar{\cM}_{\kst}$ & NMSS & DMSS & Stability criteria \\ \noalign{\vskip 1.5pt}\hline\noalign{\vskip 1.5pt}
145.8 & \makebox[2.4em][l]{$L$}$(1/2,\,0,\,1/2)$ & 3 & $11'$ & -- & all & -- \\
 & \makebox[2.4em][l]{$M$}$(1/2,\,0,\,0)$ & 3 & $11'$ & -- & all & -- \\ \noalign{\vskip 1.5pt}\hline\noalign{\vskip 1.5pt}
146.11 & \makebox[2.4em][l]{$\Gamma$}$(0,\,0,\,0)$ & 1 & $31'$ & -- & 1 of 2 & 1 \\
 & \makebox[2.4em][l]{$F$}$(0,\,1/2,\,1)$ & 3 & $11'$ & -- & all & -- \\
 & \makebox[2.4em][l]{$L$}$(-1/2,\,1/2,\,1/2)$ & 3 & $11'$ & -- & all & -- \\
 & \makebox[2.4em][l]{$T$}$(0,\,0,\,3/2)$ & 1 & $31'$ & -- & 1 of 2 & 1 \\ \noalign{\vskip 1.5pt}\hline\noalign{\vskip 1.5pt}
149.22 & \makebox[2.4em][l]{$\Gamma$}$(0,\,0,\,0)$ & 1 & $321'$ & -- & 1 of 2 & 1 \\
\end{tabular}
\end{ruledtabular}\par
\endgroup
\clearpage
\makeatletter
{\parindent\z@\@makecaption{\fnum@table}{(Continued.)}}
\makeatother
\begingroup\small\noindent
\begin{ruledtabular}
\begin{tabular}{llclccc}
MSG & $\kst$ & Arms & $\bar{\cM}_{\kst}$ & NMSS & DMSS & Stability criteria \\ \noalign{\vskip 1.5pt}\hline\noalign{\vskip 1.5pt}
169.114 & \makebox[2.4em][l]{$\Gamma$}$(0,\,0,\,0)$ & 1 & $61'$ & -- & 2 of 3 & 1 \\
 & \makebox[2.4em][l]{$K$}$(1/3,\,1/3,\,0)$ & 2 & $6'$ & \checkmark & all & 1 \\
 & \makebox[2.4em][l]{$M$}$(1/2,\,0,\,0)$ & 3 & $21'$ & -- & all & -- \\ \noalign{\vskip 1.5pt}\hline\noalign{\vskip 1.5pt}
170.118 & \makebox[2.4em][l]{$\Gamma$}$(0,\,0,\,0)$ & 1 & $61'$ & -- & 2 of 3 & 1 \\
 & \makebox[2.4em][l]{$K$}$(1/3,\,1/3,\,0)$ & 2 & $6'$ & \checkmark & all & 1 \\
 & \makebox[2.4em][l]{$M$}$(1/2,\,0,\,0)$ & 3 & $21'$ & -- & all & -- \\ \noalign{\vskip 1.5pt}\hline\noalign{\vskip 1.5pt}
171.122 & \makebox[2.4em][l]{$\Gamma$}$(0,\,0,\,0)$ & 1 & $61'$ & -- & 2 of 3 & 1 \\
\end{tabular}
\end{ruledtabular}\par
\endgroup
\clearpage
\makeatletter
{\parindent\z@\@makecaption{\fnum@table}{(Continued.)}}
\makeatother
\begingroup\small\noindent
\begin{ruledtabular}
\begin{tabular}{llclccc}
MSG & $\kst$ & Arms & $\bar{\cM}_{\kst}$ & NMSS & DMSS & Stability criteria \\ \noalign{\vskip 1.5pt}\hline\noalign{\vskip 1.5pt}
182.180 & \makebox[2.4em][l]{$K$}$(1/3,\,1/3,\,0)$ & 2 & $6'22'$ & \checkmark & all & 1 \\
 & \makebox[2.4em][l]{$M$}$(1/2,\,0,\,0)$ & 3 & $2221'$ & -- & all & -- \\ \noalign{\vskip 1.5pt}\hline\noalign{\vskip 1.5pt}
195.2 & \makebox[2.4em][l]{$\Gamma$}$(0,\,0,\,0)$ & 1 & $231'$ & -- & all & 1, 2 \\
 & \makebox[2.4em][l]{$M$}$(1/2,\,1/2,\,0)$ & 3 & $2221'$ & -- & all & -- \\
 & \makebox[2.4em][l]{$R$}$(1/2,\,1/2,\,1/2)$ & 1 & $231'$ & -- & all & 1, 2 \\
 & \makebox[2.4em][l]{$X$}$(0,\,1/2,\,0)$ & 3 & $2221'$ & -- & all & -- \\ \noalign{\vskip 1.5pt}\hline\noalign{\vskip 1.5pt}
196.5 & \makebox[2.4em][l]{$\Gamma$}$(0,\,0,\,0)$ & 1 & $231'$ & -- & all & 1, 2 \\
\end{tabular}
\end{ruledtabular}\par
\endgroup


\clearpage
\refstepcounter{table}\label{tab:zsmIII}
\makeatletter
{\parindent\z@\@makecaption{\fnum@table}{\textbf{Symmetry-enforced ZSMs that can host an MSS: type-III MSGs.}
Columns as in Table~\ref{tab:zsmI}.}}
\makeatother
\begingroup\small\noindent
\begin{ruledtabular}
\begin{tabular}{llclccc}
MSG & $\kst$ & Arms & $\bar{\cM}_{\kst}$ & NMSS & DMSS & Stability criteria \\ \noalign{\vskip 1.5pt}\hline\noalign{\vskip 1.5pt}
75.3 & \makebox[2.4em][l]{$\Gamma$}$(0,\,0,\,0)$ & 1 & $4'$ & -- & all & 1 \\
 & \makebox[2.4em][l]{$A$}$(1/2,\,1/2,\,-1/2)$ & 1 & $4'$ & -- & all & 1 \\
 & \makebox[2.4em][l]{$M$}$(1/2,\,1/2,\,0)$ & 1 & $4'$ & -- & all & 1 \\
 & \makebox[2.4em][l]{$Z$}$(0,\,0,\,-1/2)$ & 1 & $4'$ & -- & all & 1 \\ \noalign{\vskip 1.5pt}\hline\noalign{\vskip 1.5pt}
76.9 & \makebox[2.4em][l]{$\Gamma$}$(0,\,0,\,0)$ & 1 & $4'$ & -- & all & 1 \\
 & \makebox[2.4em][l]{$A$}$(1/2,\,1/2,\,-1/2)$ & 1 & $4'$ & \checkmark & -- & 1 \\
 & \makebox[2.4em][l]{$M$}$(1/2,\,1/2,\,0)$ & 1 & $4'$ & -- & all & 1 \\
 & \makebox[2.4em][l]{$Z$}$(0,\,0,\,-1/2)$ & 1 & $4'$ & \checkmark & -- & 1 \\ \noalign{\vskip 1.5pt}\hline\noalign{\vskip 1.5pt}
77.15 & \makebox[2.4em][l]{$\Gamma$}$(0,\,0,\,0)$ & 1 & $4'$ & -- & all & 1 \\
 & \makebox[2.4em][l]{$A$}$(1/2,\,1/2,\,-1/2)$ & 1 & $4'$ & -- & all & 1 \\
 & \makebox[2.4em][l]{$M$}$(1/2,\,1/2,\,0)$ & 1 & $4'$ & -- & all & 1 \\
 & \makebox[2.4em][l]{$Z$}$(0,\,0,\,-1/2)$ & 1 & $4'$ & -- & all & 1 \\ \noalign{\vskip 1.5pt}\hline\noalign{\vskip 1.5pt}
78.21 & \makebox[2.4em][l]{$\Gamma$}$(0,\,0,\,0)$ & 1 & $4'$ & -- & all & 1 \\
 & \makebox[2.4em][l]{$A$}$(1/2,\,1/2,\,-1/2)$ & 1 & $4'$ & \checkmark & -- & 1 \\
 & \makebox[2.4em][l]{$M$}$(1/2,\,1/2,\,0)$ & 1 & $4'$ & -- & all & 1 \\
 & \makebox[2.4em][l]{$Z$}$(0,\,0,\,-1/2)$ & 1 & $4'$ & \checkmark & -- & 1 \\ \noalign{\vskip 1.5pt}\hline\noalign{\vskip 1.5pt}
79.27 & \makebox[2.4em][l]{$\Gamma$}$(0,\,0,\,0)$ & 1 & $4'$ & -- & all & 1 \\
 & \makebox[2.4em][l]{$M$}$(0,\,0,\,-1)$ & 1 & $4'$ & -- & all & 1 \\
 & \makebox[2.4em][l]{$P$}$(-1/2,\,1/2,\,-1/2)$ & 1 & $4'$ & -- & all & 1 \\
 & \makebox[2.4em][l]{$\mathit{PA}$}$(1/2,\,-1/2,\,1/2)$ & 1 & $4'$ & -- & all & 1 \\ \noalign{\vskip 1.5pt}\hline\noalign{\vskip 1.5pt}
80.31 & \makebox[2.4em][l]{$\Gamma$}$(0,\,0,\,0)$ & 1 & $4'$ & -- & all & 1 \\
 & \makebox[2.4em][l]{$M$}$(0,\,0,\,-1)$ & 1 & $4'$ & -- & all & 1 \\
 & \makebox[2.4em][l]{$P$}$(-1/2,\,1/2,\,-1/2)$ & 1 & $4'$ & \checkmark & -- & 1 \\
 & \makebox[2.4em][l]{$\mathit{PA}$}$(1/2,\,-1/2,\,1/2)$ & 1 & $4'$ & \checkmark & -- & 1 \\ \noalign{\vskip 1.5pt}\hline\noalign{\vskip 1.5pt}
89.89 & \makebox[2.4em][l]{$\Gamma$}$(0,\,0,\,0)$ & 1 & $4'22'$ & -- & all & 1 \\
 & \makebox[2.4em][l]{$A$}$(1/2,\,1/2,\,1/2)$ & 1 & $4'22'$ & -- & all & 1 \\
 & \makebox[2.4em][l]{$M$}$(1/2,\,1/2,\,0)$ & 1 & $4'22'$ & -- & all & 1 \\
 & \makebox[2.4em][l]{$R$}$(0,\,1/2,\,1/2)$ & 2 & $222$ & -- & all & -- \\
 & \makebox[2.4em][l]{$X$}$(0,\,1/2,\,0)$ & 2 & $222$ & -- & all & -- \\
 & \makebox[2.4em][l]{$Z$}$(0,\,0,\,1/2)$ & 1 & $4'22'$ & -- & all & 1 \\ \noalign{\vskip 1.5pt}\hline\noalign{\vskip 1.5pt}
89.91 & \makebox[2.4em][l]{$\Gamma$}$(0,\,0,\,0)$ & 1 & $4'22'$ & -- & all & 1 \\
 & \makebox[2.4em][l]{$A$}$(1/2,\,1/2,\,1/2)$ & 1 & $4'22'$ & -- & all & 1 \\
 & \makebox[2.4em][l]{$M$}$(1/2,\,1/2,\,0)$ & 1 & $4'22'$ & -- & all & 1 \\
 & \makebox[2.4em][l]{$Z$}$(0,\,0,\,1/2)$ & 1 & $4'22'$ & -- & all & 1 \\ \noalign{\vskip 1.5pt}\hline\noalign{\vskip 1.5pt}
90.97 & \makebox[2.4em][l]{$\Gamma$}$(0,\,0,\,0)$ & 1 & $4'22'$ & -- & all & 1 \\
 & \makebox[2.4em][l]{$A$}$(1/2,\,1/2,\,1/2)$ & 1 & $4'22'$ & -- & all & 1 \\
 & \makebox[2.4em][l]{$M$}$(1/2,\,1/2,\,0)$ & 1 & $4'22'$ & -- & all & 1 \\
 & \makebox[2.4em][l]{$R$}$(0,\,1/2,\,1/2)$ & 2 & $222$ & \checkmark & -- & -- \\
 & \makebox[2.4em][l]{$X$}$(0,\,1/2,\,0)$ & 2 & $222$ & \checkmark & -- & -- \\
 & \makebox[2.4em][l]{$Z$}$(0,\,0,\,1/2)$ & 1 & $4'22'$ & -- & all & 1 \\ \noalign{\vskip 1.5pt}\hline\noalign{\vskip 1.5pt}
90.99 & \makebox[2.4em][l]{$\Gamma$}$(0,\,0,\,0)$ & 1 & $4'22'$ & -- & all & 1 \\
 & \makebox[2.4em][l]{$Z$}$(0,\,0,\,1/2)$ & 1 & $4'22'$ & -- & all & 1 \\ \noalign{\vskip 1.5pt}\hline\noalign{\vskip 1.5pt}
91.105 & \makebox[2.4em][l]{$\Gamma$}$(0,\,0,\,0)$ & 1 & $4'22'$ & -- & all & 1 \\
 & \makebox[2.4em][l]{$A$}$(1/2,\,1/2,\,1/2)$ & 1 & $4'22'$ & \checkmark & -- & 1 \\
 & \makebox[2.4em][l]{$M$}$(1/2,\,1/2,\,0)$ & 1 & $4'22'$ & -- & all & 1 \\
 & \makebox[2.4em][l]{$R$}$(0,\,1/2,\,1/2)$ & 2 & $222$ & \checkmark & -- & -- \\
 & \makebox[2.4em][l]{$X$}$(0,\,1/2,\,0)$ & 2 & $222$ & -- & all & -- \\
 & \makebox[2.4em][l]{$Z$}$(0,\,0,\,1/2)$ & 1 & $4'22'$ & \checkmark & -- & 1 \\ \noalign{\vskip 1.5pt}\hline\noalign{\vskip 1.5pt}
91.107 & \makebox[2.4em][l]{$\Gamma$}$(0,\,0,\,0)$ & 1 & $4'22'$ & -- & all & 1 \\
 & \makebox[2.4em][l]{$A$}$(1/2,\,1/2,\,1/2)$ & 1 & $4'22'$ & \checkmark & -- & 1 \\
 & \makebox[2.4em][l]{$M$}$(1/2,\,1/2,\,0)$ & 1 & $4'22'$ & -- & all & 1 \\
 & \makebox[2.4em][l]{$Z$}$(0,\,0,\,1/2)$ & 1 & $4'22'$ & \checkmark & -- & 1 \\ \noalign{\vskip 1.5pt}\hline\noalign{\vskip 1.5pt}
92.113 & \makebox[2.4em][l]{$\Gamma$}$(0,\,0,\,0)$ & 1 & $4'22'$ & -- & all & 1 \\
 & \makebox[2.4em][l]{$A$}$(1/2,\,1/2,\,1/2)$ & 1 & $4'22'$ & \checkmark & -- & 1 \\
\end{tabular}
\end{ruledtabular}\par
\endgroup
\clearpage
\makeatletter
{\parindent\z@\@makecaption{\fnum@table}{(Continued.)}}
\makeatother
\begingroup\small\noindent
\begin{ruledtabular}
\begin{tabular}{llclccc}
MSG & $\kst$ & Arms & $\bar{\cM}_{\kst}$ & NMSS & DMSS & Stability criteria \\ \noalign{\vskip 1.5pt}\hline\noalign{\vskip 1.5pt}
92.113 & \makebox[2.4em][l]{$M$}$(1/2,\,1/2,\,0)$ & 1 & $4'22'$ & -- & all & 1 \\
 & \makebox[2.4em][l]{$R$}$(0,\,1/2,\,1/2)$ & 2 & $222$ & -- & all & -- \\
 & \makebox[2.4em][l]{$X$}$(0,\,1/2,\,0)$ & 2 & $222$ & \checkmark & -- & -- \\
 & \makebox[2.4em][l]{$Z$}$(0,\,0,\,1/2)$ & 1 & $4'22'$ & \checkmark & -- & 1 \\ \noalign{\vskip 1.5pt}\hline\noalign{\vskip 1.5pt}
92.115 & \makebox[2.4em][l]{$\Gamma$}$(0,\,0,\,0)$ & 1 & $4'22'$ & -- & all & 1 \\
 & \makebox[2.4em][l]{$Z$}$(0,\,0,\,1/2)$ & 1 & $4'22'$ & \checkmark & -- & 1 \\ \noalign{\vskip 1.5pt}\hline\noalign{\vskip 1.5pt}
93.121 & \makebox[2.4em][l]{$\Gamma$}$(0,\,0,\,0)$ & 1 & $4'22'$ & -- & all & 1 \\
 & \makebox[2.4em][l]{$A$}$(1/2,\,1/2,\,1/2)$ & 1 & $4'22'$ & -- & all & 1 \\
 & \makebox[2.4em][l]{$M$}$(1/2,\,1/2,\,0)$ & 1 & $4'22'$ & -- & all & 1 \\
 & \makebox[2.4em][l]{$R$}$(0,\,1/2,\,1/2)$ & 2 & $222$ & -- & all & -- \\
 & \makebox[2.4em][l]{$X$}$(0,\,1/2,\,0)$ & 2 & $222$ & -- & all & -- \\
 & \makebox[2.4em][l]{$Z$}$(0,\,0,\,1/2)$ & 1 & $4'22'$ & -- & all & 1 \\ \noalign{\vskip 1.5pt}\hline\noalign{\vskip 1.5pt}
93.123 & \makebox[2.4em][l]{$\Gamma$}$(0,\,0,\,0)$ & 1 & $4'22'$ & -- & all & 1 \\
 & \makebox[2.4em][l]{$A$}$(1/2,\,1/2,\,1/2)$ & 1 & $4'22'$ & -- & all & 1 \\
 & \makebox[2.4em][l]{$M$}$(1/2,\,1/2,\,0)$ & 1 & $4'22'$ & -- & all & 1 \\
 & \makebox[2.4em][l]{$Z$}$(0,\,0,\,1/2)$ & 1 & $4'22'$ & -- & all & 1 \\ \noalign{\vskip 1.5pt}\hline\noalign{\vskip 1.5pt}
94.129 & \makebox[2.4em][l]{$\Gamma$}$(0,\,0,\,0)$ & 1 & $4'22'$ & -- & all & 1 \\
 & \makebox[2.4em][l]{$A$}$(1/2,\,1/2,\,1/2)$ & 1 & $4'22'$ & -- & all & 1 \\
 & \makebox[2.4em][l]{$M$}$(1/2,\,1/2,\,0)$ & 1 & $4'22'$ & -- & all & 1 \\
 & \makebox[2.4em][l]{$R$}$(0,\,1/2,\,1/2)$ & 2 & $222$ & \checkmark & -- & -- \\
 & \makebox[2.4em][l]{$X$}$(0,\,1/2,\,0)$ & 2 & $222$ & \checkmark & -- & -- \\
 & \makebox[2.4em][l]{$Z$}$(0,\,0,\,1/2)$ & 1 & $4'22'$ & -- & all & 1 \\ \noalign{\vskip 1.5pt}\hline\noalign{\vskip 1.5pt}
94.131 & \makebox[2.4em][l]{$\Gamma$}$(0,\,0,\,0)$ & 1 & $4'22'$ & -- & all & 1 \\
 & \makebox[2.4em][l]{$Z$}$(0,\,0,\,1/2)$ & 1 & $4'22'$ & -- & all & 1 \\ \noalign{\vskip 1.5pt}\hline\noalign{\vskip 1.5pt}
95.137 & \makebox[2.4em][l]{$\Gamma$}$(0,\,0,\,0)$ & 1 & $4'22'$ & -- & all & 1 \\
 & \makebox[2.4em][l]{$A$}$(1/2,\,1/2,\,1/2)$ & 1 & $4'22'$ & \checkmark & -- & 1 \\
 & \makebox[2.4em][l]{$M$}$(1/2,\,1/2,\,0)$ & 1 & $4'22'$ & -- & all & 1 \\
 & \makebox[2.4em][l]{$R$}$(0,\,1/2,\,1/2)$ & 2 & $222$ & \checkmark & -- & -- \\
 & \makebox[2.4em][l]{$X$}$(0,\,1/2,\,0)$ & 2 & $222$ & -- & all & -- \\
 & \makebox[2.4em][l]{$Z$}$(0,\,0,\,1/2)$ & 1 & $4'22'$ & \checkmark & -- & 1 \\ \noalign{\vskip 1.5pt}\hline\noalign{\vskip 1.5pt}
95.139 & \makebox[2.4em][l]{$\Gamma$}$(0,\,0,\,0)$ & 1 & $4'22'$ & -- & all & 1 \\
 & \makebox[2.4em][l]{$A$}$(1/2,\,1/2,\,1/2)$ & 1 & $4'22'$ & \checkmark & -- & 1 \\
 & \makebox[2.4em][l]{$M$}$(1/2,\,1/2,\,0)$ & 1 & $4'22'$ & -- & all & 1 \\
 & \makebox[2.4em][l]{$Z$}$(0,\,0,\,1/2)$ & 1 & $4'22'$ & \checkmark & -- & 1 \\ \noalign{\vskip 1.5pt}\hline\noalign{\vskip 1.5pt}
96.145 & \makebox[2.4em][l]{$\Gamma$}$(0,\,0,\,0)$ & 1 & $4'22'$ & -- & all & 1 \\
 & \makebox[2.4em][l]{$A$}$(1/2,\,1/2,\,1/2)$ & 1 & $4'22'$ & \checkmark & -- & 1 \\
 & \makebox[2.4em][l]{$M$}$(1/2,\,1/2,\,0)$ & 1 & $4'22'$ & -- & all & 1 \\
 & \makebox[2.4em][l]{$R$}$(0,\,1/2,\,1/2)$ & 2 & $222$ & -- & all & -- \\
 & \makebox[2.4em][l]{$X$}$(0,\,1/2,\,0)$ & 2 & $222$ & \checkmark & -- & -- \\
 & \makebox[2.4em][l]{$Z$}$(0,\,0,\,1/2)$ & 1 & $4'22'$ & \checkmark & -- & 1 \\ \noalign{\vskip 1.5pt}\hline\noalign{\vskip 1.5pt}
96.147 & \makebox[2.4em][l]{$\Gamma$}$(0,\,0,\,0)$ & 1 & $4'22'$ & -- & all & 1 \\
 & \makebox[2.4em][l]{$Z$}$(0,\,0,\,1/2)$ & 1 & $4'22'$ & \checkmark & -- & 1 \\ \noalign{\vskip 1.5pt}\hline\noalign{\vskip 1.5pt}
97.153 & \makebox[2.4em][l]{$\Gamma$}$(0,\,0,\,0)$ & 1 & $4'22'$ & -- & all & 1 \\
 & \makebox[2.4em][l]{$M$}$(1,\,1,\,1)$ & 1 & $4'22'$ & -- & all & 1 \\
 & \makebox[2.4em][l]{$P$}$(1/2,\,1/2,\,1/2)$ & 1 & $4'22'$ & -- & all & 1 \\
 & \makebox[2.4em][l]{$\mathit{PA}$}$(-1/2,\,-1/2,\,-1/2)$ & 1 & $4'22'$ & -- & all & 1 \\ \noalign{\vskip 1.5pt}\hline\noalign{\vskip 1.5pt}
97.155 & \makebox[2.4em][l]{$\Gamma$}$(0,\,0,\,0)$ & 1 & $4'22'$ & -- & all & 1 \\
 & \makebox[2.4em][l]{$M$}$(0,\,0,\,1)$ & 1 & $4'22'$ & -- & all & 1 \\
 & \makebox[2.4em][l]{$P$}$(1/2,\,1/2,\,1/2)$ & 2 & $4'$ & -- & all & -- \\
 & \makebox[2.4em][l]{$X$}$(1/2,\,1/2,\,0)$ & 2 & $222$ & -- & all & -- \\ \noalign{\vskip 1.5pt}\hline\noalign{\vskip 1.5pt}
98.159 & \makebox[2.4em][l]{$\Gamma$}$(0,\,0,\,0)$ & 1 & $4'22'$ & -- & all & 1 \\
 & \makebox[2.4em][l]{$M$}$(1,\,1,\,1)$ & 1 & $4'22'$ & -- & all & 1 \\
 & \makebox[2.4em][l]{$P$}$(1/2,\,1/2,\,1/2)$ & 1 & $4'22'$ & \checkmark & -- & 1 \\
 & \makebox[2.4em][l]{$\mathit{PA}$}$(-1/2,\,-1/2,\,-1/2)$ & 1 & $4'22'$ & \checkmark & -- & 1 \\ \noalign{\vskip 1.5pt}\hline\noalign{\vskip 1.5pt}
98.161 & \makebox[2.4em][l]{$\Gamma$}$(0,\,0,\,0)$ & 1 & $4'22'$ & -- & all & 1 \\
\end{tabular}
\end{ruledtabular}\par
\endgroup
\clearpage
\makeatletter
{\parindent\z@\@makecaption{\fnum@table}{(Continued.)}}
\makeatother
\begingroup\small\noindent
\begin{ruledtabular}
\begin{tabular}{llclccc}
MSG & $\kst$ & Arms & $\bar{\cM}_{\kst}$ & NMSS & DMSS & Stability criteria \\ \noalign{\vskip 1.5pt}\hline\noalign{\vskip 1.5pt}
98.161 & \makebox[2.4em][l]{$M$}$(0,\,0,\,1)$ & 1 & $4'22'$ & -- & all & 1 \\
 & \makebox[2.4em][l]{$P$}$(1/2,\,1/2,\,1/2)$ & 2 & $4'$ & \checkmark & -- & -- \\
 & \makebox[2.4em][l]{$X$}$(1/2,\,1/2,\,0)$ & 2 & $222$ & -- & all & -- \\ \noalign{\vskip 1.5pt}\hline\noalign{\vskip 1.5pt}
168.111 & \makebox[2.4em][l]{$\Gamma$}$(0,\,0,\,0)$ & 1 & $6'$ & \checkmark & all & 1 \\
 & \makebox[2.4em][l]{$A$}$(0,\,0,\,1/2)$ & 1 & $6'$ & \checkmark & all & 1 \\
 & \makebox[2.4em][l]{$H$}$(1/3,\,1/3,\,1/2)$ & 1 & $6'$ & \checkmark & all & 1 \\
 & \makebox[2.4em][l]{$\mathit{HA}$}$(-1/3,\,-1/3,\,-1/2)$ & 1 & $6'$ & \checkmark & all & 1 \\
 & \makebox[2.4em][l]{$K$}$(1/3,\,1/3,\,0)$ & 1 & $6'$ & \checkmark & all & 1 \\
 & \makebox[2.4em][l]{$\mathit{KA}$}$(-1/3,\,-1/3,\,0)$ & 1 & $6'$ & \checkmark & all & 1 \\ \noalign{\vskip 1.5pt}\hline\noalign{\vskip 1.5pt}
169.115 & \makebox[2.4em][l]{$\Gamma$}$(0,\,0,\,0)$ & 1 & $6'$ & \checkmark & all & 1 \\
 & \makebox[2.4em][l]{$K$}$(1/3,\,1/3,\,0)$ & 1 & $6'$ & \checkmark & all & 1 \\
 & \makebox[2.4em][l]{$\mathit{KA}$}$(-1/3,\,-1/3,\,0)$ & 1 & $6'$ & \checkmark & all & 1 \\ \noalign{\vskip 1.5pt}\hline\noalign{\vskip 1.5pt}
170.119 & \makebox[2.4em][l]{$\Gamma$}$(0,\,0,\,0)$ & 1 & $6'$ & \checkmark & all & 1 \\
 & \makebox[2.4em][l]{$K$}$(1/3,\,1/3,\,0)$ & 1 & $6'$ & \checkmark & all & 1 \\
 & \makebox[2.4em][l]{$\mathit{KA}$}$(-1/3,\,-1/3,\,0)$ & 1 & $6'$ & \checkmark & all & 1 \\ \noalign{\vskip 1.5pt}\hline\noalign{\vskip 1.5pt}
171.123 & \makebox[2.4em][l]{$\Gamma$}$(0,\,0,\,0)$ & 1 & $6'$ & \checkmark & all & 1 \\
 & \makebox[2.4em][l]{$A$}$(0,\,0,\,1/2)$ & 1 & $6'$ & \checkmark & all & 1 \\
 & \makebox[2.4em][l]{$H$}$(1/3,\,1/3,\,1/2)$ & 1 & $6'$ & \checkmark & all & 1 \\
 & \makebox[2.4em][l]{$\mathit{HA}$}$(-1/3,\,-1/3,\,-1/2)$ & 1 & $6'$ & \checkmark & all & 1 \\
 & \makebox[2.4em][l]{$K$}$(1/3,\,1/3,\,0)$ & 1 & $6'$ & \checkmark & all & 1 \\
 & \makebox[2.4em][l]{$\mathit{KA}$}$(-1/3,\,-1/3,\,0)$ & 1 & $6'$ & \checkmark & all & 1 \\ \noalign{\vskip 1.5pt}\hline\noalign{\vskip 1.5pt}
172.127 & \makebox[2.4em][l]{$\Gamma$}$(0,\,0,\,0)$ & 1 & $6'$ & \checkmark & all & 1 \\
 & \makebox[2.4em][l]{$A$}$(0,\,0,\,1/2)$ & 1 & $6'$ & \checkmark & all & 1 \\
 & \makebox[2.4em][l]{$H$}$(1/3,\,1/3,\,1/2)$ & 1 & $6'$ & \checkmark & all & 1 \\
 & \makebox[2.4em][l]{$\mathit{HA}$}$(-1/3,\,-1/3,\,-1/2)$ & 1 & $6'$ & \checkmark & all & 1 \\
 & \makebox[2.4em][l]{$K$}$(1/3,\,1/3,\,0)$ & 1 & $6'$ & \checkmark & all & 1 \\
 & \makebox[2.4em][l]{$\mathit{KA}$}$(-1/3,\,-1/3,\,0)$ & 1 & $6'$ & \checkmark & all & 1 \\ \noalign{\vskip 1.5pt}\hline\noalign{\vskip 1.5pt}
173.131 & \makebox[2.4em][l]{$\Gamma$}$(0,\,0,\,0)$ & 1 & $6'$ & \checkmark & all & 1 \\
 & \makebox[2.4em][l]{$K$}$(1/3,\,1/3,\,0)$ & 1 & $6'$ & \checkmark & all & 1 \\
 & \makebox[2.4em][l]{$\mathit{KA}$}$(-1/3,\,-1/3,\,0)$ & 1 & $6'$ & \checkmark & all & 1 \\ \noalign{\vskip 1.5pt}\hline\noalign{\vskip 1.5pt}
177.151 & \makebox[2.4em][l]{$\Gamma$}$(0,\,0,\,0)$ & 1 & $6'22'$ & \checkmark & all & 1 \\
 & \makebox[2.4em][l]{$A$}$(0,\,0,\,1/2)$ & 1 & $6'22'$ & \checkmark & all & 1 \\
 & \makebox[2.4em][l]{$H$}$(1/3,\,1/3,\,1/2)$ & 2 & $6'$ & \checkmark & all & -- \\
 & \makebox[2.4em][l]{$K$}$(1/3,\,1/3,\,0)$ & 2 & $6'$ & \checkmark & all & -- \\ \noalign{\vskip 1.5pt}\hline\noalign{\vskip 1.5pt}
177.152 & \makebox[2.4em][l]{$\Gamma$}$(0,\,0,\,0)$ & 1 & $6'22'$ & \checkmark & all & 1 \\
 & \makebox[2.4em][l]{$A$}$(0,\,0,\,1/2)$ & 1 & $6'22'$ & \checkmark & all & 1 \\
 & \makebox[2.4em][l]{$H$}$(1/3,\,1/3,\,1/2)$ & 1 & $6'22'$ & \checkmark & all & 1 \\
 & \makebox[2.4em][l]{$\mathit{HA}$}$(-1/3,\,-1/3,\,-1/2)$ & 1 & $6'22'$ & \checkmark & all & 1 \\
 & \makebox[2.4em][l]{$K$}$(1/3,\,1/3,\,0)$ & 1 & $6'22'$ & \checkmark & all & 1 \\
 & \makebox[2.4em][l]{$\mathit{KA}$}$(-1/3,\,-1/3,\,0)$ & 1 & $6'22'$ & \checkmark & all & 1 \\ \noalign{\vskip 1.5pt}\hline\noalign{\vskip 1.5pt}
178.157 & \makebox[2.4em][l]{$\Gamma$}$(0,\,0,\,0)$ & 1 & $6'22'$ & \checkmark & all & 1 \\
 & \makebox[2.4em][l]{$K$}$(1/3,\,1/3,\,0)$ & 2 & $6'$ & \checkmark & all & -- \\ \noalign{\vskip 1.5pt}\hline\noalign{\vskip 1.5pt}
178.158 & \makebox[2.4em][l]{$\Gamma$}$(0,\,0,\,0)$ & 1 & $6'22'$ & \checkmark & all & 1 \\
 & \makebox[2.4em][l]{$K$}$(1/3,\,1/3,\,0)$ & 1 & $6'22'$ & \checkmark & all & 1 \\
 & \makebox[2.4em][l]{$\mathit{KA}$}$(-1/3,\,-1/3,\,0)$ & 1 & $6'22'$ & \checkmark & all & 1 \\ \noalign{\vskip 1.5pt}\hline\noalign{\vskip 1.5pt}
179.163 & \makebox[2.4em][l]{$\Gamma$}$(0,\,0,\,0)$ & 1 & $6'22'$ & \checkmark & all & 1 \\
 & \makebox[2.4em][l]{$K$}$(1/3,\,1/3,\,0)$ & 2 & $6'$ & \checkmark & all & -- \\ \noalign{\vskip 1.5pt}\hline\noalign{\vskip 1.5pt}
179.164 & \makebox[2.4em][l]{$\Gamma$}$(0,\,0,\,0)$ & 1 & $6'22'$ & \checkmark & all & 1 \\
 & \makebox[2.4em][l]{$K$}$(1/3,\,1/3,\,0)$ & 1 & $6'22'$ & \checkmark & all & 1 \\
 & \makebox[2.4em][l]{$\mathit{KA}$}$(-1/3,\,-1/3,\,0)$ & 1 & $6'22'$ & \checkmark & all & 1 \\ \noalign{\vskip 1.5pt}\hline\noalign{\vskip 1.5pt}
180.169 & \makebox[2.4em][l]{$\Gamma$}$(0,\,0,\,0)$ & 1 & $6'22'$ & \checkmark & all & 1 \\
 & \makebox[2.4em][l]{$A$}$(0,\,0,\,1/2)$ & 1 & $6'22'$ & \checkmark & all & 1 \\
 & \makebox[2.4em][l]{$H$}$(1/3,\,1/3,\,1/2)$ & 2 & $6'$ & \checkmark & all & -- \\
 & \makebox[2.4em][l]{$K$}$(1/3,\,1/3,\,0)$ & 2 & $6'$ & \checkmark & all & -- \\
\end{tabular}
\end{ruledtabular}\par
\endgroup
\clearpage
\makeatletter
{\parindent\z@\@makecaption{\fnum@table}{(Continued.)}}
\makeatother
\begingroup\small\noindent
\begin{ruledtabular}
\begin{tabular}{llclccc}
MSG & $\kst$ & Arms & $\bar{\cM}_{\kst}$ & NMSS & DMSS & Stability criteria \\ \noalign{\vskip 1.5pt}\hline\noalign{\vskip 1.5pt}
180.170 & \makebox[2.4em][l]{$\Gamma$}$(0,\,0,\,0)$ & 1 & $6'22'$ & \checkmark & all & 1 \\
 & \makebox[2.4em][l]{$A$}$(0,\,0,\,1/2)$ & 1 & $6'22'$ & \checkmark & all & 1 \\
 & \makebox[2.4em][l]{$H$}$(1/3,\,1/3,\,1/2)$ & 1 & $6'22'$ & \checkmark & all & 1 \\
 & \makebox[2.4em][l]{$\mathit{HA}$}$(-1/3,\,-1/3,\,-1/2)$ & 1 & $6'22'$ & \checkmark & all & 1 \\
 & \makebox[2.4em][l]{$K$}$(1/3,\,1/3,\,0)$ & 1 & $6'22'$ & \checkmark & all & 1 \\
 & \makebox[2.4em][l]{$\mathit{KA}$}$(-1/3,\,-1/3,\,0)$ & 1 & $6'22'$ & \checkmark & all & 1 \\ \noalign{\vskip 1.5pt}\hline\noalign{\vskip 1.5pt}
181.175 & \makebox[2.4em][l]{$\Gamma$}$(0,\,0,\,0)$ & 1 & $6'22'$ & \checkmark & all & 1 \\
 & \makebox[2.4em][l]{$A$}$(0,\,0,\,1/2)$ & 1 & $6'22'$ & \checkmark & all & 1 \\
 & \makebox[2.4em][l]{$H$}$(1/3,\,1/3,\,1/2)$ & 2 & $6'$ & \checkmark & all & -- \\
 & \makebox[2.4em][l]{$K$}$(1/3,\,1/3,\,0)$ & 2 & $6'$ & \checkmark & all & -- \\ \noalign{\vskip 1.5pt}\hline\noalign{\vskip 1.5pt}
181.176 & \makebox[2.4em][l]{$\Gamma$}$(0,\,0,\,0)$ & 1 & $6'22'$ & \checkmark & all & 1 \\
 & \makebox[2.4em][l]{$A$}$(0,\,0,\,1/2)$ & 1 & $6'22'$ & \checkmark & all & 1 \\
 & \makebox[2.4em][l]{$H$}$(1/3,\,1/3,\,1/2)$ & 1 & $6'22'$ & \checkmark & all & 1 \\
 & \makebox[2.4em][l]{$\mathit{HA}$}$(-1/3,\,-1/3,\,-1/2)$ & 1 & $6'22'$ & \checkmark & all & 1 \\
 & \makebox[2.4em][l]{$K$}$(1/3,\,1/3,\,0)$ & 1 & $6'22'$ & \checkmark & all & 1 \\
 & \makebox[2.4em][l]{$\mathit{KA}$}$(-1/3,\,-1/3,\,0)$ & 1 & $6'22'$ & \checkmark & all & 1 \\ \noalign{\vskip 1.5pt}\hline\noalign{\vskip 1.5pt}
182.181 & \makebox[2.4em][l]{$\Gamma$}$(0,\,0,\,0)$ & 1 & $6'22'$ & \checkmark & all & 1 \\
 & \makebox[2.4em][l]{$K$}$(1/3,\,1/3,\,0)$ & 2 & $6'$ & \checkmark & all & -- \\ \noalign{\vskip 1.5pt}\hline\noalign{\vskip 1.5pt}
182.182 & \makebox[2.4em][l]{$\Gamma$}$(0,\,0,\,0)$ & 1 & $6'22'$ & \checkmark & all & 1 \\
 & \makebox[2.4em][l]{$K$}$(1/3,\,1/3,\,0)$ & 1 & $6'22'$ & \checkmark & all & 1 \\
 & \makebox[2.4em][l]{$\mathit{KA}$}$(-1/3,\,-1/3,\,0)$ & 1 & $6'22'$ & \checkmark & all & 1 \\ \noalign{\vskip 1.5pt}\hline\noalign{\vskip 1.5pt}
207.42 & \makebox[2.4em][l]{$\Gamma$}$(0,\,0,\,0)$ & 1 & $4'32'$ & -- & all & 1, 2 \\
 & \makebox[2.4em][l]{$M$}$(1/2,\,1/2,\,0)$ & 3 & $4'22'$ & -- & all & -- \\
 & \makebox[2.4em][l]{$R$}$(1/2,\,1/2,\,1/2)$ & 1 & $4'32'$ & -- & all & 1, 2 \\
 & \makebox[2.4em][l]{$X$}$(0,\,1/2,\,0)$ & 3 & $4'22'$ & -- & all & -- \\ \noalign{\vskip 1.5pt}\hline\noalign{\vskip 1.5pt}
208.46 & \makebox[2.4em][l]{$\Gamma$}$(0,\,0,\,0)$ & 1 & $4'32'$ & -- & all & 1, 2 \\
 & \makebox[2.4em][l]{$M$}$(1/2,\,1/2,\,0)$ & 3 & $4'22'$ & -- & all & -- \\
 & \makebox[2.4em][l]{$R$}$(1/2,\,1/2,\,1/2)$ & 1 & $4'32'$ & -- & all & 1, 2 \\
 & \makebox[2.4em][l]{$X$}$(0,\,1/2,\,0)$ & 3 & $4'22'$ & -- & all & -- \\ \noalign{\vskip 1.5pt}\hline\noalign{\vskip 1.5pt}
209.50 & \makebox[2.4em][l]{$\Gamma$}$(0,\,0,\,0)$ & 1 & $4'32'$ & -- & all & 1, 2 \\
 & \makebox[2.4em][l]{$W$}$(1/2,\,1,\,0)$ & 6 & $4'$ & -- & all & -- \\
 & \makebox[2.4em][l]{$X$}$(0,\,1,\,0)$ & 3 & $4'22'$ & -- & all & -- \\ \noalign{\vskip 1.5pt}\hline\noalign{\vskip 1.5pt}
210.54 & \makebox[2.4em][l]{$\Gamma$}$(0,\,0,\,0)$ & 1 & $4'32'$ & -- & all & 1, 2 \\
 & \makebox[2.4em][l]{$W$}$(1/2,\,1,\,0)$ & 6 & $4'$ & \checkmark & -- & -- \\
 & \makebox[2.4em][l]{$X$}$(0,\,1,\,0)$ & 3 & $4'22'$ & -- & all & -- \\ \noalign{\vskip 1.5pt}\hline\noalign{\vskip 1.5pt}
211.58 & \makebox[2.4em][l]{$\Gamma$}$(0,\,0,\,0)$ & 1 & $4'32'$ & -- & all & 1, 2 \\
 & \makebox[2.4em][l]{$H$}$(1,\,1,\,1)$ & 1 & $4'32'$ & -- & all & 1, 2 \\
 & \makebox[2.4em][l]{$P$}$(1/2,\,1/2,\,1/2)$ & 1 & $4'32'$ & -- & all & 1, 2 \\
 & \makebox[2.4em][l]{$\mathit{PA}$}$(-1/2,\,-1/2,\,-1/2)$ & 1 & $4'32'$ & -- & all & 1, 2 \\ \noalign{\vskip 1.5pt}\hline\noalign{\vskip 1.5pt}
212.61 & \makebox[2.4em][l]{$\Gamma$}$(0,\,0,\,0)$ & 1 & $4'32'$ & -- & all & 1, 2 \\
 & \makebox[2.4em][l]{$M$}$(1/2,\,1/2,\,0)$ & 3 & $4'22'$ & -- & all & -- \\
 & \makebox[2.4em][l]{$R$}$(1/2,\,1/2,\,1/2)$ & 1 & $4'32'$ & \checkmark & -- & 1, 2 \\
 & \makebox[2.4em][l]{$X$}$(0,\,1/2,\,0)$ & 3 & $4'22'$ & \checkmark & -- & -- \\ \noalign{\vskip 1.5pt}\hline\noalign{\vskip 1.5pt}
213.65 & \makebox[2.4em][l]{$\Gamma$}$(0,\,0,\,0)$ & 1 & $4'32'$ & -- & all & 1, 2 \\
 & \makebox[2.4em][l]{$M$}$(1/2,\,1/2,\,0)$ & 3 & $4'22'$ & -- & all & -- \\
 & \makebox[2.4em][l]{$R$}$(1/2,\,1/2,\,1/2)$ & 1 & $4'32'$ & \checkmark & -- & 1, 2 \\
 & \makebox[2.4em][l]{$X$}$(0,\,1/2,\,0)$ & 3 & $4'22'$ & \checkmark & -- & -- \\ \noalign{\vskip 1.5pt}\hline\noalign{\vskip 1.5pt}
214.69 & \makebox[2.4em][l]{$\Gamma$}$(0,\,0,\,0)$ & 1 & $4'32'$ & -- & all & 1, 2 \\
 & \makebox[2.4em][l]{$H$}$(1,\,1,\,1)$ & 1 & $4'32'$ & -- & all & 1, 2 \\
 & \makebox[2.4em][l]{$P$}$(1/2,\,1/2,\,1/2)$ & 1 & $4'32'$ & \checkmark & -- & 1, 2 \\
 & \makebox[2.4em][l]{$\mathit{PA}$}$(-1/2,\,-1/2,\,-1/2)$ & 1 & $4'32'$ & \checkmark & -- & 1, 2 \\
\end{tabular}
\end{ruledtabular}\par
\endgroup


\clearpage
\refstepcounter{table}\label{tab:zsmIV}
\makeatletter
{\parindent\z@\@makecaption{\fnum@table}{\textbf{Symmetry-enforced ZSMs that can host an MSS: type-IV MSGs.}
Columns as in Table~\ref{tab:zsmI}.}}
\makeatother
\begingroup\small\noindent
\begin{ruledtabular}
\begin{tabular}{llclccc}
MSG & $\kst$ & Arms & $\bar{\cM}_{\kst}$ & NMSS & DMSS & Stability criteria \\ \noalign{\vskip 1.5pt}\hline\noalign{\vskip 1.5pt}
1.3 & \makebox[2.4em][l]{$\Gamma$}$(0,\,0,\,0)$ & 1 & $11'$ & -- & all & 1 \\
 & \makebox[2.4em][l]{$R$}$(1/2,\,1/2,\,1/2)$ & 1 & $11'$ & \checkmark & -- & 1 \\
 & \makebox[2.4em][l]{$T$}$(0,\,1/2,\,1/2)$ & 1 & $11'$ & \checkmark & -- & 1 \\
 & \makebox[2.4em][l]{$U$}$(1/2,\,0,\,1/2)$ & 1 & $11'$ & \checkmark & -- & 1 \\
 & \makebox[2.4em][l]{$V$}$(1/2,\,1/2,\,0)$ & 1 & $11'$ & -- & all & 1 \\
 & \makebox[2.4em][l]{$X$}$(1/2,\,0,\,0)$ & 1 & $11'$ & -- & all & 1 \\
 & \makebox[2.4em][l]{$Y$}$(0,\,1/2,\,0)$ & 1 & $11'$ & -- & all & 1 \\
\end{tabular}
\end{ruledtabular}\par
\endgroup
\clearpage
\makeatletter
{\parindent\z@\@makecaption{\fnum@table}{(Continued.)}}
\makeatother
\begingroup\small\noindent
\begin{ruledtabular}
\begin{tabular}{llclccc}
MSG & $\kst$ & Arms & $\bar{\cM}_{\kst}$ & NMSS & DMSS & Stability criteria \\ \noalign{\vskip 1.5pt}\hline\noalign{\vskip 1.5pt}
5.17 & \makebox[2.4em][l]{$Y$}$(0,\,1,\,0)$ & 1 & $21'$ & -- & all & 1 \\ \noalign{\vskip 1.5pt}\hline\noalign{\vskip 1.5pt}
16.4 & \makebox[2.4em][l]{$\Gamma$}$(0,\,0,\,0)$ & 1 & $2221'$ & -- & all & 1 \\
 & \makebox[2.4em][l]{$T$}$(0,\,1/2,\,1/2)$ & 1 & $2221'$ & -- & all & 1 \\
 & \makebox[2.4em][l]{$Y$}$(0,\,1/2,\,0)$ & 1 & $2221'$ & -- & all & 1 \\
 & \makebox[2.4em][l]{$Z$}$(0,\,0,\,1/2)$ & 1 & $2221'$ & -- & all & 1 \\ \noalign{\vskip 1.5pt}\hline\noalign{\vskip 1.5pt}
16.5 & \makebox[2.4em][l]{$\Gamma$}$(0,\,0,\,0)$ & 1 & $2221'$ & -- & all & 1 \\
 & \makebox[2.4em][l]{$Z$}$(0,\,0,\,1/2)$ & 1 & $2221'$ & -- & all & 1 \\
\end{tabular}
\end{ruledtabular}\par
\endgroup
\clearpage
\makeatletter
{\parindent\z@\@makecaption{\fnum@table}{(Continued.)}}
\makeatother
\begingroup\small\noindent
\begin{ruledtabular}
\begin{tabular}{llclccc}
MSG & $\kst$ & Arms & $\bar{\cM}_{\kst}$ & NMSS & DMSS & Stability criteria \\ \noalign{\vskip 1.5pt}\hline\noalign{\vskip 1.5pt}
19.30 & \makebox[2.4em][l]{$U$}$(1/2,\,0,\,1/2)$ & 1 & $2221'$ & -- & all & 1 \\
 & \makebox[2.4em][l]{$X$}$(1/2,\,0,\,0)$ & 1 & $2221'$ & \checkmark & -- & 1 \\
 & \makebox[2.4em][l]{$Y$}$(0,\,1/2,\,0)$ & 1 & $2221'$ & \checkmark & -- & 1 \\
 & \makebox[2.4em][l]{$Z$}$(0,\,0,\,1/2)$ & 1 & $2221'$ & \checkmark & -- & 1 \\ \noalign{\vskip 1.5pt}\hline\noalign{\vskip 1.5pt}
20.35 & \makebox[2.4em][l]{$\Gamma$}$(0,\,0,\,0)$ & 1 & $2221'$ & -- & all & 1 \\
 & \makebox[2.4em][l]{$R$}$(1/2,\,1/2,\,1/2)$ & 2 & $21'$ & \checkmark & -- & -- \\
 & \makebox[2.4em][l]{$S$}$(1/2,\,1/2,\,0)$ & 2 & $21'$ & -- & all & -- \\
\end{tabular}
\end{ruledtabular}\par
\endgroup
\clearpage
\makeatletter
{\parindent\z@\@makecaption{\fnum@table}{(Continued.)}}
\makeatother
\begingroup\small\noindent
\begin{ruledtabular}
\begin{tabular}{llclccc}
MSG & $\kst$ & Arms & $\bar{\cM}_{\kst}$ & NMSS & DMSS & Stability criteria \\ \noalign{\vskip 1.5pt}\hline\noalign{\vskip 1.5pt}
75.5 & \makebox[2.4em][l]{$X$}$(0,\,1/2,\,0)$ & 2 & $21'$ & \checkmark & -- & -- \\
 & \makebox[2.4em][l]{$Z$}$(0,\,0,\,1/2)$ & 1 & $41'$ & -- & all & 1 \\ \noalign{\vskip 1.5pt}\hline\noalign{\vskip 1.5pt}
75.6 & \makebox[2.4em][l]{$\Gamma$}$(0,\,0,\,0)$ & 1 & $41'$ & -- & all & 1 \\
 & \makebox[2.4em][l]{$M$}$(1/2,\,1/2,\,0)$ & 1 & $41'$ & -- & all & 1 \\
 & \makebox[2.4em][l]{$X$}$(0,\,1/2,\,0)$ & 2 & $21'$ & \checkmark & -- & -- \\ \noalign{\vskip 1.5pt}\hline\noalign{\vskip 1.5pt}
76.10 & \makebox[2.4em][l]{$\Gamma$}$(0,\,0,\,0)$ & 1 & $41'$ & -- & all & 1 \\
 & \makebox[2.4em][l]{$A$}$(1/2,\,1/2,\,1/2)$ & 1 & $41'$ & \checkmark & -- & 1 \\
\end{tabular}
\end{ruledtabular}\par
\endgroup
\clearpage
\makeatletter
{\parindent\z@\@makecaption{\fnum@table}{(Continued.)}}
\makeatother
\begingroup\small\noindent
\begin{ruledtabular}
\begin{tabular}{llclccc}
MSG & $\kst$ & Arms & $\bar{\cM}_{\kst}$ & NMSS & DMSS & Stability criteria \\ \noalign{\vskip 1.5pt}\hline\noalign{\vskip 1.5pt}
80.32 & \makebox[2.4em][l]{$P$}$(1/2,\,1/2,\,1/2)$ & 2 & $4'$ & \checkmark & -- & 1 \\
 & \makebox[2.4em][l]{$X$}$(1/2,\,1/2,\,0)$ & 2 & $21'$ & -- & all & -- \\ \noalign{\vskip 1.5pt}\hline\noalign{\vskip 1.5pt}
89.92 & \makebox[2.4em][l]{$\Gamma$}$(0,\,0,\,0)$ & 1 & $4221'$ & -- & all & 1 \\
 & \makebox[2.4em][l]{$M$}$(1/2,\,1/2,\,0)$ & 1 & $4221'$ & -- & all & 1 \\
 & \makebox[2.4em][l]{$X$}$(0,\,1/2,\,0)$ & 2 & $2221'$ & -- & all & -- \\ \noalign{\vskip 1.5pt}\hline\noalign{\vskip 1.5pt}
89.93 & \makebox[2.4em][l]{$\Gamma$}$(0,\,0,\,0)$ & 1 & $4221'$ & -- & all & 1 \\
 & \makebox[2.4em][l]{$Z$}$(0,\,0,\,1/2)$ & 1 & $4221'$ & -- & all & 1 \\
\end{tabular}
\end{ruledtabular}\par
\endgroup
\clearpage
\makeatletter
{\parindent\z@\@makecaption{\fnum@table}{(Continued.)}}
\makeatother
\begingroup\small\noindent
\begin{ruledtabular}
\begin{tabular}{llclccc}
MSG & $\kst$ & Arms & $\bar{\cM}_{\kst}$ & NMSS & DMSS & Stability criteria \\ \noalign{\vskip 1.5pt}\hline\noalign{\vskip 1.5pt}
94.134 & \makebox[2.4em][l]{$X$}$(0,\,1/2,\,0)$ & 2 & $2221'$ & \checkmark & -- & -- \\ \noalign{\vskip 1.5pt}\hline\noalign{\vskip 1.5pt}
95.140 & \makebox[2.4em][l]{$\Gamma$}$(0,\,0,\,0)$ & 1 & $4221'$ & -- & all & 1 \\
 & \makebox[2.4em][l]{$A$}$(1/2,\,1/2,\,1/2)$ & 1 & $4221'$ & \checkmark & -- & 1 \\
 & \makebox[2.4em][l]{$M$}$(1/2,\,1/2,\,0)$ & 1 & $4221'$ & -- & all & 1 \\
 & \makebox[2.4em][l]{$R$}$(0,\,1/2,\,1/2)$ & 2 & $2221'$ & \checkmark & -- & -- \\
 & \makebox[2.4em][l]{$X$}$(0,\,1/2,\,0)$ & 2 & $2221'$ & -- & all & -- \\
 & \makebox[2.4em][l]{$Z$}$(0,\,0,\,1/2)$ & 1 & $4221'$ & \checkmark & -- & 1 \\
\end{tabular}
\end{ruledtabular}\par
\endgroup
\clearpage
\makeatletter
{\parindent\z@\@makecaption{\fnum@table}{(Continued.)}}
\makeatother
\begingroup\small\noindent
\begin{ruledtabular}
\begin{tabular}{llclccc}
MSG & $\kst$ & Arms & $\bar{\cM}_{\kst}$ & NMSS & DMSS & Stability criteria \\ \noalign{\vskip 1.5pt}\hline\noalign{\vskip 1.5pt}
150.28 & \makebox[2.4em][l]{$K$}$(1/3,\,1/3,\,0)$ & 2 & $32$ & \checkmark & all & 1 \\
 & \makebox[2.4em][l]{$L$}$(1/2,\,0,\,1/2)$ & 3 & $21'$ & \checkmark & -- & -- \\
 & \makebox[2.4em][l]{$M$}$(1/2,\,0,\,0)$ & 3 & $21'$ & -- & all & -- \\ \noalign{\vskip 1.5pt}\hline\noalign{\vskip 1.5pt}
151.32 & \makebox[2.4em][l]{$\Gamma$}$(0,\,0,\,0)$ & 1 & $321'$ & -- & 1 of 2 & 1 \\
 & \makebox[2.4em][l]{$A$}$(0,\,0,\,1/2)$ & 1 & $321'$ & \checkmark & -- & 1 \\
 & \makebox[2.4em][l]{$L$}$(1/2,\,0,\,1/2)$ & 3 & $21'$ & \checkmark & -- & -- \\
 & \makebox[2.4em][l]{$M$}$(1/2,\,0,\,0)$ & 3 & $21'$ & -- & all & -- \\
\end{tabular}
\end{ruledtabular}\par
\endgroup
\clearpage
\makeatletter
{\parindent\z@\@makecaption{\fnum@table}{(Continued.)}}
\makeatother
\begingroup\small\noindent
\begin{ruledtabular}
\begin{tabular}{llclccc}
MSG & $\kst$ & Arms & $\bar{\cM}_{\kst}$ & NMSS & DMSS & Stability criteria \\ \noalign{\vskip 1.5pt}\hline\noalign{\vskip 1.5pt}
177.154 & \makebox[2.4em][l]{$K$}$(1/3,\,1/3,\,0)$ & 2 & $6'22'$ & \checkmark & all & 1 \\
 & \makebox[2.4em][l]{$M$}$(1/2,\,0,\,0)$ & 3 & $2221'$ & -- & all & -- \\ \noalign{\vskip 1.5pt}\hline\noalign{\vskip 1.5pt}
178.160 & \makebox[2.4em][l]{$\Gamma$}$(0,\,0,\,0)$ & 1 & $6221'$ & -- & 2 of 3 & 1 \\
 & \makebox[2.4em][l]{$A$}$(0,\,0,\,1/2)$ & 1 & $6221'$ & \checkmark & -- & 1 \\
 & \makebox[2.4em][l]{$H$}$(1/3,\,1/3,\,1/2)$ & 2 & $6'22'$ & \checkmark & all & 1 \\
 & \makebox[2.4em][l]{$K$}$(1/3,\,1/3,\,0)$ & 2 & $6'22'$ & \checkmark & all & 1 \\
 & \makebox[2.4em][l]{$L$}$(1/2,\,0,\,1/2)$ & 3 & $2221'$ & \checkmark & -- & -- \\
\end{tabular}
\end{ruledtabular}\par
\endgroup


\clearpage
\refstepcounter{table}\label{tab:chars}
\makeatletter
{\parindent\z@\@makecaption{\fnum@table}{\textbf{Co-irreps at the $75$ rows of Tables~\ref{tab:zsmI}, \ref{tab:zsmII} and \ref{tab:zsmIV} where only some 2D co-irreps allow a Weyl-like crossing.}
The 2D co-irreps that allow a Weyl-like crossing and the one that does not, by their names on the Bilbao Crystallographic Server; see the text of Sec.~\ref{app:table}.}}
\makeatother
\begingroup\small\noindent
\begin{ruledtabular}
\begin{tabular}{lllll}
MSG & $\kst$ & $\bar{\cM}_{\kst}$ & Weyl-like & Not Weyl-like \\ \noalign{\vskip 1.5pt}\hline\noalign{\vskip 1.5pt}
177.149 & \makebox[2.4em][l]{$\Gamma$}$(0,\,0,\,0)$ & $622$ & $\bar{\Gamma}_{8}$, $\bar{\Gamma}_{9}$ & $\bar{\Gamma}_{7}$ \\
 & \makebox[2.4em][l]{$A$}$(0,\,0,\,1/2)$ & $622$ & $\bar{A}_{8}$, $\bar{A}_{9}$ & $\bar{A}_{7}$ \\ \noalign{\vskip 1.5pt}\hline\noalign{\vskip 1.5pt}
178.155 & \makebox[2.4em][l]{$\Gamma$}$(0,\,0,\,0)$ & $622$ & $\bar{\Gamma}_{8}$, $\bar{\Gamma}_{9}$ & $\bar{\Gamma}_{7}$ \\ \noalign{\vskip 1.5pt}\hline\noalign{\vskip 1.5pt}
179.161 & \makebox[2.4em][l]{$\Gamma$}$(0,\,0,\,0)$ & $622$ & $\bar{\Gamma}_{8}$, $\bar{\Gamma}_{9}$ & $\bar{\Gamma}_{7}$ \\ \noalign{\vskip 1.5pt}\hline\noalign{\vskip 1.5pt}
180.167 & \makebox[2.4em][l]{$\Gamma$}$(0,\,0,\,0)$ & $622$ & $\bar{\Gamma}_{8}$, $\bar{\Gamma}_{9}$ & $\bar{\Gamma}_{7}$ \\
 & \makebox[2.4em][l]{$A$}$(0,\,0,\,1/2)$ & $622$ & $\bar{A}_{8}$, $\bar{A}_{9}$ & $\bar{A}_{7}$ \\ \noalign{\vskip 1.5pt}\hline\noalign{\vskip 1.5pt}
181.173 & \makebox[2.4em][l]{$\Gamma$}$(0,\,0,\,0)$ & $622$ & $\bar{\Gamma}_{8}$, $\bar{\Gamma}_{9}$ & $\bar{\Gamma}_{7}$ \\
 & \makebox[2.4em][l]{$A$}$(0,\,0,\,1/2)$ & $622$ & $\bar{A}_{8}$, $\bar{A}_{9}$ & $\bar{A}_{7}$ \\ \noalign{\vskip 1.5pt}\hline\noalign{\vskip 1.5pt}
182.179 & \makebox[2.4em][l]{$\Gamma$}$(0,\,0,\,0)$ & $622$ & $\bar{\Gamma}_{8}$, $\bar{\Gamma}_{9}$ & $\bar{\Gamma}_{7}$ \\ \noalign{\vskip 1.5pt}\hline\noalign{\vskip 1.5pt}
143.2 & \makebox[2.4em][l]{$\Gamma$}$(0,\,0,\,0)$ & $31'$ & $\bar{\Gamma}_{5}\bar{\Gamma}_{6}$ & $\bar{\Gamma}_{4}\bar{\Gamma}_{4}$ \\
 & \makebox[2.4em][l]{$A$}$(0,\,0,\,1/2)$ & $31'$ & $\bar{A}_{5}\bar{A}_{6}$ & $\bar{A}_{4}\bar{A}_{4}$ \\ \noalign{\vskip 1.5pt}\hline\noalign{\vskip 1.5pt}
144.5 & \makebox[2.4em][l]{$\Gamma$}$(0,\,0,\,0)$ & $31'$ & $\bar{\Gamma}_{5}\bar{\Gamma}_{6}$ & $\bar{\Gamma}_{4}\bar{\Gamma}_{4}$ \\
 & \makebox[2.4em][l]{$A$}$(0,\,0,\,1/2)$ & $31'$ & $\bar{A}_{4}\bar{A}_{6}$ & $\bar{A}_{5}\bar{A}_{5}$ \\ \noalign{\vskip 1.5pt}\hline\noalign{\vskip 1.5pt}
145.8 & \makebox[2.4em][l]{$\Gamma$}$(0,\,0,\,0)$ & $31'$ & $\bar{\Gamma}_{5}\bar{\Gamma}_{6}$ & $\bar{\Gamma}_{4}\bar{\Gamma}_{4}$ \\
 & \makebox[2.4em][l]{$A$}$(0,\,0,\,1/2)$ & $31'$ & $\bar{A}_{4}\bar{A}_{5}$ & $\bar{A}_{6}\bar{A}_{6}$ \\ \noalign{\vskip 1.5pt}\hline\noalign{\vskip 1.5pt}
146.11 & \makebox[2.4em][l]{$\Gamma$}$(0,\,0,\,0)$ & $31'$ & $\bar{\Gamma}_{5}\bar{\Gamma}_{6}$ & $\bar{\Gamma}_{4}\bar{\Gamma}_{4}$ \\
 & \makebox[2.4em][l]{$T$}$(0,\,0,\,3/2)$ & $31'$ & $\bar{T}_{5}\bar{T}_{6}$ & $\bar{T}_{4}\bar{T}_{4}$ \\ \noalign{\vskip 1.5pt}\hline\noalign{\vskip 1.5pt}
149.22 & \makebox[2.4em][l]{$\Gamma$}$(0,\,0,\,0)$ & $321'$ & $\bar{\Gamma}_{6}$ & $\bar{\Gamma}_{4}\bar{\Gamma}_{5}$ \\
 & \makebox[2.4em][l]{$A$}$(0,\,0,\,1/2)$ & $321'$ & $\bar{A}_{6}$ & $\bar{A}_{4}\bar{A}_{5}$ \\ \noalign{\vskip 1.5pt}\hline\noalign{\vskip 1.5pt}
150.26 & \makebox[2.4em][l]{$\Gamma$}$(0,\,0,\,0)$ & $321'$ & $\bar{\Gamma}_{6}$ & $\bar{\Gamma}_{4}\bar{\Gamma}_{5}$ \\
 & \makebox[2.4em][l]{$A$}$(0,\,0,\,1/2)$ & $321'$ & $\bar{A}_{6}$ & $\bar{A}_{4}\bar{A}_{5}$ \\ \noalign{\vskip 1.5pt}\hline\noalign{\vskip 1.5pt}
151.30 & \makebox[2.4em][l]{$\Gamma$}$(0,\,0,\,0)$ & $321'$ & $\bar{\Gamma}_{6}$ & $\bar{\Gamma}_{4}\bar{\Gamma}_{5}$ \\
 & \makebox[2.4em][l]{$A$}$(0,\,0,\,1/2)$ & $321'$ & $\bar{A}_{6}$ & $\bar{A}_{4}\bar{A}_{5}$ \\ \noalign{\vskip 1.5pt}\hline\noalign{\vskip 1.5pt}
152.34 & \makebox[2.4em][l]{$\Gamma$}$(0,\,0,\,0)$ & $321'$ & $\bar{\Gamma}_{6}$ & $\bar{\Gamma}_{4}\bar{\Gamma}_{5}$ \\
 & \makebox[2.4em][l]{$A$}$(0,\,0,\,1/2)$ & $321'$ & $\bar{A}_{6}$ & $\bar{A}_{4}\bar{A}_{5}$ \\ \noalign{\vskip 1.5pt}\hline\noalign{\vskip 1.5pt}
153.38 & \makebox[2.4em][l]{$\Gamma$}$(0,\,0,\,0)$ & $321'$ & $\bar{\Gamma}_{6}$ & $\bar{\Gamma}_{4}\bar{\Gamma}_{5}$ \\
 & \makebox[2.4em][l]{$A$}$(0,\,0,\,1/2)$ & $321'$ & $\bar{A}_{6}$ & $\bar{A}_{4}\bar{A}_{5}$ \\ \noalign{\vskip 1.5pt}\hline\noalign{\vskip 1.5pt}
154.42 & \makebox[2.4em][l]{$\Gamma$}$(0,\,0,\,0)$ & $321'$ & $\bar{\Gamma}_{6}$ & $\bar{\Gamma}_{4}\bar{\Gamma}_{5}$ \\
 & \makebox[2.4em][l]{$A$}$(0,\,0,\,1/2)$ & $321'$ & $\bar{A}_{6}$ & $\bar{A}_{4}\bar{A}_{5}$ \\ \noalign{\vskip 1.5pt}\hline\noalign{\vskip 1.5pt}
155.46 & \makebox[2.4em][l]{$\Gamma$}$(0,\,0,\,0)$ & $321'$ & $\bar{\Gamma}_{6}$ & $\bar{\Gamma}_{4}\bar{\Gamma}_{5}$ \\
 & \makebox[2.4em][l]{$T$}$(0,\,0,\,3/2)$ & $321'$ & $\bar{T}_{6}$ & $\bar{T}_{4}\bar{T}_{5}$ \\ \noalign{\vskip 1.5pt}\hline\noalign{\vskip 1.5pt}
168.110 & \makebox[2.4em][l]{$\Gamma$}$(0,\,0,\,0)$ & $61'$ & $\bar{\Gamma}_{10}\bar{\Gamma}_{11}$, $\bar{\Gamma}_{12}\bar{\Gamma}_{9}$ & $\bar{\Gamma}_{7}\bar{\Gamma}_{8}$ \\
 & \makebox[2.4em][l]{$A$}$(0,\,0,\,1/2)$ & $61'$ & $\bar{A}_{10}\bar{A}_{11}$, $\bar{A}_{12}\bar{A}_{9}$ & $\bar{A}_{7}\bar{A}_{8}$ \\ \noalign{\vskip 1.5pt}\hline\noalign{\vskip 1.5pt}
169.114 & \makebox[2.4em][l]{$\Gamma$}$(0,\,0,\,0)$ & $61'$ & $\bar{\Gamma}_{10}\bar{\Gamma}_{11}$, $\bar{\Gamma}_{12}\bar{\Gamma}_{9}$ & $\bar{\Gamma}_{7}\bar{\Gamma}_{8}$ \\ \noalign{\vskip 1.5pt}\hline\noalign{\vskip 1.5pt}
170.118 & \makebox[2.4em][l]{$\Gamma$}$(0,\,0,\,0)$ & $61'$ & $\bar{\Gamma}_{10}\bar{\Gamma}_{11}$, $\bar{\Gamma}_{12}\bar{\Gamma}_{9}$ & $\bar{\Gamma}_{7}\bar{\Gamma}_{8}$ \\ \noalign{\vskip 1.5pt}\hline\noalign{\vskip 1.5pt}
171.122 & \makebox[2.4em][l]{$\Gamma$}$(0,\,0,\,0)$ & $61'$ & $\bar{\Gamma}_{10}\bar{\Gamma}_{11}$, $\bar{\Gamma}_{12}\bar{\Gamma}_{9}$ & $\bar{\Gamma}_{7}\bar{\Gamma}_{8}$ \\
 & \makebox[2.4em][l]{$A$}$(0,\,0,\,1/2)$ & $61'$ & $\bar{A}_{8}\bar{A}_{9}$, $\bar{A}_{10}\bar{A}_{7}$ & $\bar{A}_{11}\bar{A}_{12}$ \\ \noalign{\vskip 1.5pt}\hline\noalign{\vskip 1.5pt}
172.126 & \makebox[2.4em][l]{$\Gamma$}$(0,\,0,\,0)$ & $61'$ & $\bar{\Gamma}_{10}\bar{\Gamma}_{11}$, $\bar{\Gamma}_{12}\bar{\Gamma}_{9}$ & $\bar{\Gamma}_{7}\bar{\Gamma}_{8}$ \\
 & \makebox[2.4em][l]{$A$}$(0,\,0,\,1/2)$ & $61'$ & $\bar{A}_{11}\bar{A}_{8}$, $\bar{A}_{12}\bar{A}_{7}$ & $\bar{A}_{10}\bar{A}_{9}$ \\ \noalign{\vskip 1.5pt}\hline\noalign{\vskip 1.5pt}
173.130 & \makebox[2.4em][l]{$\Gamma$}$(0,\,0,\,0)$ & $61'$ & $\bar{\Gamma}_{10}\bar{\Gamma}_{11}$, $\bar{\Gamma}_{12}\bar{\Gamma}_{9}$ & $\bar{\Gamma}_{7}\bar{\Gamma}_{8}$ \\ \noalign{\vskip 1.5pt}\hline\noalign{\vskip 1.5pt}
177.150 & \makebox[2.4em][l]{$\Gamma$}$(0,\,0,\,0)$ & $6221'$ & $\bar{\Gamma}_{8}$, $\bar{\Gamma}_{9}$ & $\bar{\Gamma}_{7}$ \\
 & \makebox[2.4em][l]{$A$}$(0,\,0,\,1/2)$ & $6221'$ & $\bar{A}_{8}$, $\bar{A}_{9}$ & $\bar{A}_{7}$ \\ \noalign{\vskip 1.5pt}\hline\noalign{\vskip 1.5pt}
178.156 & \makebox[2.4em][l]{$\Gamma$}$(0,\,0,\,0)$ & $6221'$ & $\bar{\Gamma}_{8}$, $\bar{\Gamma}_{9}$ & $\bar{\Gamma}_{7}$ \\ \noalign{\vskip 1.5pt}\hline\noalign{\vskip 1.5pt}
179.162 & \makebox[2.4em][l]{$\Gamma$}$(0,\,0,\,0)$ & $6221'$ & $\bar{\Gamma}_{8}$, $\bar{\Gamma}_{9}$ & $\bar{\Gamma}_{7}$ \\ \noalign{\vskip 1.5pt}\hline\noalign{\vskip 1.5pt}
180.168 & \makebox[2.4em][l]{$\Gamma$}$(0,\,0,\,0)$ & $6221'$ & $\bar{\Gamma}_{8}$, $\bar{\Gamma}_{9}$ & $\bar{\Gamma}_{7}$ \\
 & \makebox[2.4em][l]{$A$}$(0,\,0,\,1/2)$ & $6221'$ & $\bar{A}_{8}$, $\bar{A}_{9}$ & $\bar{A}_{7}$ \\
\end{tabular}
\end{ruledtabular}\par
\endgroup
\clearpage
\makeatletter
{\parindent\z@\@makecaption{\fnum@table}{(Continued.)}}
\makeatother
\begingroup\small\noindent
\begin{ruledtabular}
\begin{tabular}{lllll}
MSG & $\kst$ & $\bar{\cM}_{\kst}$ & Weyl-like & Not Weyl-like \\ \noalign{\vskip 1.5pt}\hline\noalign{\vskip 1.5pt}
181.174 & \makebox[2.4em][l]{$\Gamma$}$(0,\,0,\,0)$ & $6221'$ & $\bar{\Gamma}_{8}$, $\bar{\Gamma}_{9}$ & $\bar{\Gamma}_{7}$ \\
 & \makebox[2.4em][l]{$A$}$(0,\,0,\,1/2)$ & $6221'$ & $\bar{A}_{8}$, $\bar{A}_{9}$ & $\bar{A}_{7}$ \\ \noalign{\vskip 1.5pt}\hline\noalign{\vskip 1.5pt}
182.180 & \makebox[2.4em][l]{$\Gamma$}$(0,\,0,\,0)$ & $6221'$ & $\bar{\Gamma}_{8}$, $\bar{\Gamma}_{9}$ & $\bar{\Gamma}_{7}$ \\ \noalign{\vskip 1.5pt}\hline\noalign{\vskip 1.5pt}
196.5 & \makebox[2.4em][l]{$L$}$(1/2,\,1/2,\,1/2)$ & $31'$ & $\bar{L}_{5}\bar{L}_{6}$ & $\bar{L}_{4}\bar{L}_{4}$ \\ \noalign{\vskip 1.5pt}\hline\noalign{\vskip 1.5pt}
209.49 & \makebox[2.4em][l]{$L$}$(1/2,\,1/2,\,1/2)$ & $321'$ & $\bar{L}_{6}$ & $\bar{L}_{4}\bar{L}_{5}$ \\ \noalign{\vskip 1.5pt}\hline\noalign{\vskip 1.5pt}
210.53 & \makebox[2.4em][l]{$L$}$(1/2,\,1/2,\,1/2)$ & $321'$ & $\bar{L}_{6}$ & $\bar{L}_{4}\bar{L}_{5}$ \\ \noalign{\vskip 1.5pt}\hline\noalign{\vskip 1.5pt}
143.3 & \makebox[2.4em][l]{$\Gamma$}$(0,\,0,\,0)$ & $31'$ & $\bar{\Gamma}_{5}\bar{\Gamma}_{6}$ & $\bar{\Gamma}_{4}\bar{\Gamma}_{4}$ \\ \noalign{\vskip 1.5pt}\hline\noalign{\vskip 1.5pt}
144.6 & \makebox[2.4em][l]{$\Gamma$}$(0,\,0,\,0)$ & $31'$ & $\bar{\Gamma}_{5}\bar{\Gamma}_{6}$ & $\bar{\Gamma}_{4}\bar{\Gamma}_{4}$ \\ \noalign{\vskip 1.5pt}\hline\noalign{\vskip 1.5pt}
145.9 & \makebox[2.4em][l]{$\Gamma$}$(0,\,0,\,0)$ & $31'$ & $\bar{\Gamma}_{5}\bar{\Gamma}_{6}$ & $\bar{\Gamma}_{4}\bar{\Gamma}_{4}$ \\ \noalign{\vskip 1.5pt}\hline\noalign{\vskip 1.5pt}
146.12 & \makebox[2.4em][l]{$\Gamma$}$(0,\,0,\,0)$ & $31'$ & $\bar{\Gamma}_{5}\bar{\Gamma}_{6}$ & $\bar{\Gamma}_{4}\bar{\Gamma}_{4}$ \\ \noalign{\vskip 1.5pt}\hline\noalign{\vskip 1.5pt}
149.24 & \makebox[2.4em][l]{$\Gamma$}$(0,\,0,\,0)$ & $321'$ & $\bar{\Gamma}_{6}$ & $\bar{\Gamma}_{4}\bar{\Gamma}_{5}$ \\ \noalign{\vskip 1.5pt}\hline\noalign{\vskip 1.5pt}
150.28 & \makebox[2.4em][l]{$\Gamma$}$(0,\,0,\,0)$ & $321'$ & $\bar{\Gamma}_{6}$ & $\bar{\Gamma}_{4}\bar{\Gamma}_{5}$ \\ \noalign{\vskip 1.5pt}\hline\noalign{\vskip 1.5pt}
151.32 & \makebox[2.4em][l]{$\Gamma$}$(0,\,0,\,0)$ & $321'$ & $\bar{\Gamma}_{6}$ & $\bar{\Gamma}_{4}\bar{\Gamma}_{5}$ \\ \noalign{\vskip 1.5pt}\hline\noalign{\vskip 1.5pt}
152.36 & \makebox[2.4em][l]{$\Gamma$}$(0,\,0,\,0)$ & $321'$ & $\bar{\Gamma}_{6}$ & $\bar{\Gamma}_{4}\bar{\Gamma}_{5}$ \\ \noalign{\vskip 1.5pt}\hline\noalign{\vskip 1.5pt}
153.40 & \makebox[2.4em][l]{$\Gamma$}$(0,\,0,\,0)$ & $321'$ & $\bar{\Gamma}_{6}$ & $\bar{\Gamma}_{4}\bar{\Gamma}_{5}$ \\ \noalign{\vskip 1.5pt}\hline\noalign{\vskip 1.5pt}
154.44 & \makebox[2.4em][l]{$\Gamma$}$(0,\,0,\,0)$ & $321'$ & $\bar{\Gamma}_{6}$ & $\bar{\Gamma}_{4}\bar{\Gamma}_{5}$ \\ \noalign{\vskip 1.5pt}\hline\noalign{\vskip 1.5pt}
155.48 & \makebox[2.4em][l]{$\Gamma$}$(0,\,0,\,0)$ & $321'$ & $\bar{\Gamma}_{6}$ & $\bar{\Gamma}_{4}\bar{\Gamma}_{5}$ \\ \noalign{\vskip 1.5pt}\hline\noalign{\vskip 1.5pt}
168.112 & \makebox[2.4em][l]{$\Gamma$}$(0,\,0,\,0)$ & $61'$ & $\bar{\Gamma}_{10}\bar{\Gamma}_{11}$, $\bar{\Gamma}_{12}\bar{\Gamma}_{9}$ & $\bar{\Gamma}_{7}\bar{\Gamma}_{8}$ \\ \noalign{\vskip 1.5pt}\hline\noalign{\vskip 1.5pt}
169.116 & \makebox[2.4em][l]{$\Gamma$}$(0,\,0,\,0)$ & $61'$ & $\bar{\Gamma}_{10}\bar{\Gamma}_{11}$, $\bar{\Gamma}_{12}\bar{\Gamma}_{9}$ & $\bar{\Gamma}_{7}\bar{\Gamma}_{8}$ \\ \noalign{\vskip 1.5pt}\hline\noalign{\vskip 1.5pt}
170.120 & \makebox[2.4em][l]{$\Gamma$}$(0,\,0,\,0)$ & $61'$ & $\bar{\Gamma}_{10}\bar{\Gamma}_{11}$, $\bar{\Gamma}_{12}\bar{\Gamma}_{9}$ & $\bar{\Gamma}_{7}\bar{\Gamma}_{8}$ \\ \noalign{\vskip 1.5pt}\hline\noalign{\vskip 1.5pt}
171.124 & \makebox[2.4em][l]{$\Gamma$}$(0,\,0,\,0)$ & $61'$ & $\bar{\Gamma}_{10}\bar{\Gamma}_{11}$, $\bar{\Gamma}_{12}\bar{\Gamma}_{9}$ & $\bar{\Gamma}_{7}\bar{\Gamma}_{8}$ \\ \noalign{\vskip 1.5pt}\hline\noalign{\vskip 1.5pt}
172.128 & \makebox[2.4em][l]{$\Gamma$}$(0,\,0,\,0)$ & $61'$ & $\bar{\Gamma}_{10}\bar{\Gamma}_{11}$, $\bar{\Gamma}_{12}\bar{\Gamma}_{9}$ & $\bar{\Gamma}_{7}\bar{\Gamma}_{8}$ \\ \noalign{\vskip 1.5pt}\hline\noalign{\vskip 1.5pt}
173.132 & \makebox[2.4em][l]{$\Gamma$}$(0,\,0,\,0)$ & $61'$ & $\bar{\Gamma}_{10}\bar{\Gamma}_{11}$, $\bar{\Gamma}_{12}\bar{\Gamma}_{9}$ & $\bar{\Gamma}_{7}\bar{\Gamma}_{8}$ \\ \noalign{\vskip 1.5pt}\hline\noalign{\vskip 1.5pt}
177.154 & \makebox[2.4em][l]{$\Gamma$}$(0,\,0,\,0)$ & $6221'$ & $\bar{\Gamma}_{8}$, $\bar{\Gamma}_{9}$ & $\bar{\Gamma}_{7}$ \\ \noalign{\vskip 1.5pt}\hline\noalign{\vskip 1.5pt}
178.160 & \makebox[2.4em][l]{$\Gamma$}$(0,\,0,\,0)$ & $6221'$ & $\bar{\Gamma}_{8}$, $\bar{\Gamma}_{9}$ & $\bar{\Gamma}_{7}$ \\ \noalign{\vskip 1.5pt}\hline\noalign{\vskip 1.5pt}
179.166 & \makebox[2.4em][l]{$\Gamma$}$(0,\,0,\,0)$ & $6221'$ & $\bar{\Gamma}_{8}$, $\bar{\Gamma}_{9}$ & $\bar{\Gamma}_{7}$ \\ \noalign{\vskip 1.5pt}\hline\noalign{\vskip 1.5pt}
180.172 & \makebox[2.4em][l]{$\Gamma$}$(0,\,0,\,0)$ & $6221'$ & $\bar{\Gamma}_{8}$, $\bar{\Gamma}_{9}$ & $\bar{\Gamma}_{7}$ \\ \noalign{\vskip 1.5pt}\hline\noalign{\vskip 1.5pt}
181.178 & \makebox[2.4em][l]{$\Gamma$}$(0,\,0,\,0)$ & $6221'$ & $\bar{\Gamma}_{8}$, $\bar{\Gamma}_{9}$ & $\bar{\Gamma}_{7}$ \\ \noalign{\vskip 1.5pt}\hline\noalign{\vskip 1.5pt}
182.184 & \makebox[2.4em][l]{$\Gamma$}$(0,\,0,\,0)$ & $6221'$ & $\bar{\Gamma}_{8}$, $\bar{\Gamma}_{9}$ & $\bar{\Gamma}_{7}$ \\
\end{tabular}
\end{ruledtabular}\par
\endgroup


\end{document}